\documentclass[preprint,12pt]{elsarticle}
\usepackage[T1]{fontenc}
\usepackage{tabularx,booktabs,makecell}
\usepackage[export]{adjustbox}
\usepackage[english]{babel}
\usepackage{amssymb}
\usepackage{amsthm}
\usepackage{amsmath}
\usepackage{bm}
\usepackage{gensymb}
\usepackage[framemethod=tikz]{mdframed}
\usepackage{subcaption}
\usepackage{setspace}
\usepackage{graphicx}
\usepackage[colorlinks=true,linkcolor=blue]{hyperref}%
\usepackage{enumitem}
\usepackage[version=4]{mhchem}
\usepackage{array}

\setlist{leftmargin=2mm}
\addto\captionsenglish{}
\setlist[itemize]{noitemsep, topsep=0pt, parsep=0pt}
\usepackage{xcolor,soul}
\sethlcolor{yellow}
\usepackage{placeins}
\usepackage{afterpage}
\usepackage{float}
\newfloat{summarybox}{htbp}{lob}[section]
\floatname{summarybox}{Box}
\DeclareUnicodeCharacter{2212}{-}
\journal{Computer Methods in Applied Mechanics and Engineering}
\usepackage{titlesec}
\usepackage{letltxmacro}
\LetLtxMacro{\originaleqref}{\eqref}
\renewcommand{\eqref}{Eqn.~\originaleqref}
\PassOptionsToPackage{numbers,sort&compress,square}{natbib}
\usepackage[margin=1in]{geometry}

\titleformat{\paragraph}
{\normalfont\normalsize\textit}{\theparagraph}{1em}{}
\titlespacing*{\paragraph}
{14pt}{1ex plus 1ex minus 0.2ex}{1ex plus .2ex}

\begin{document}

\begin{frontmatter}

% \title{Chemo-hydro-mechanical phase-field fracture in reactive porous media: A comparative study of coupled solution strategies}

\title{Solution Schemes for Coupled Reactive Transport and Phase-Field Fracture in Geomaterials}

\author[inst1]{Mohamed Elkhodbia\corref{cor1}}
\ead{Mohamed.Elkhodbia@nyu.edu}
\author[inst1]{Maithah M. Alaleeli}
\author[inst1]{Mostafa E. Mobasher\corref{cor1}}
\ead{mostafa.mobasher@nyu.edu}
\cortext[cor1]{Corresponding author}
\affiliation[inst1]{organization={Civil and Urban Engineering Department},
            addressline={New York University Abu Dhabi},
            city={Abu Dhabi},
            postcode={129188},
            country={United Arab Emirates}}

\begin{abstract}
Injected fluids can dissolve, weaken, and fracture reactive rock, potentially compromising the integrity of CO$_2$ storage, geothermal reservoirs, and waste repositories. Modeling this process requires strongly coupled mechanical, hydraulic, chemical, and phase-field equations, and the solution scheme controls accuracy, cost, and convergence. This study investigates seven solution schemes for chemo-hydro-mechanical phase-field fracture, implemented in the open-source C++ library deal.II. Three are staggered: (1) single-pass, (2) multi-pass, and (3) mixed; two are partially staggered: (4) displacement--pressure and (5) displacement--phase-field; and two are monolithic: (6) quasi-Newton (L-BFGS) and (7) Newton. Performance is quantified by \textit{accuracy} (deviation from the multi-pass solution (2)), \textit{cost} (wall-clock time and iteration counts), and \textit{robustness} (completion and iteration-burst factors). We evaluate the schemes on tension, shear, and dissolution-assisted hydraulic fracture, and simulations with flow or chemistry disabled quantify the effect of each coupling. Whenever they converge, the multi-pass, partially staggered, and monolithic schemes agree within $1.5\%$ in failure displacement, peak force, and final source pressure. The single-pass and mixed schemes are inexpensive and always complete, but their accuracy depends on the time step size; therefore, they are suitable for rapid screening. The multi-pass and displacement--pressure schemes always converge but are expensive. The Newton scheme does not complete every test. The quasi-Newton scheme is the cheapest when it converges, but does not complete the hydraulic fracture problem. The partially staggered displacement--phase-field scheme, solved with L-BFGS, completes every test at near-lowest cost and is recommended as the preferred scheme for the problems considered. 
\end{abstract}


\end{frontmatter}
\section{Introduction}
The integrity of subsurface rock is critical to geological storage, geothermal energy extraction, and long-term waste containment~\cite{viswanathan2022fluid}. In these systems, deformation, fracture, fluid flow, and chemical reactions interact. For CO$_2$ sequestration, the injected CO$_2$ dissolves in the pore fluid, acidifies it, and promotes the dissolution of reactive minerals such as calcite~\cite{holzheid2016dissolution}. Dissolution increases porosity and degrades the rock's stiffness and strength. At the same time, the injection pressure can cause the rock to crack or pre-existing cracks to propagate, which in turn create preferential paths for the fluid and the dissolved CO$_2$. These processes reinforce one another and can produce localized alteration and time-dependent deformation~\cite{ilgen2019}. Predicting failure under these conditions therefore requires a framework in which deformation, fracture, flow, and reactive transport evolve together. The resulting nonlinear partial differential equations are strongly coupled~\cite{wick2020multiphysics}, and the scheme used to solve them affects both the accuracy and the cost of the simulation.

Two classes of schemes are used for coupled multiphysics problems, monolithic and staggered~\cite{wick2020multiphysics,jin2027monolithic}. A monolithic scheme solves all fields in one system of equations. Its Newton-type variants differ in the Jacobian blocks they retain and in whether the Jacobian is reassembled at every iteration or updated from previous iterates, as in quasi-Newton methods~\cite{nocedal2006numerical}. A staggered scheme solves the fields one after another, either once per increment (single-pass) or until the coupled residual converges (multi-pass)~\cite{kim2011stability,farrell2017linear,jin2027monolithic}. A partially staggered scheme groups some fields into one sub-problem. The variants differ in cost per iteration, in how accurately they capture the coupling, and in how reliably they converge.

Modeling fracture brings its own challenges to multiphysics modeling. Discrete approaches based on linear elastic fracture mechanics (LEFM) represent the crack as a sharp discontinuity and have been widely used for fluid-driven fracture in porous media~\cite{boone1990numerical,adachi2007computer}. Cohesive zone models replace the singular crack tip by a process zone governed by a traction--separation law~\cite{schrefler2006adaptive,carrier2012numerical}. In both approaches, the crack path must be tracked explicitly, and the mesh must conform to it or be remeshed as the crack grows. The extended finite element method (XFEM) avoids remeshing by enriching the approximation near the crack~\cite{moes1999finite,mohammadnejad2013hydro}. However, it still requires tracking of the crack front and additional criteria for crack initiation and branching, which becomes demanding in coupled problems~\cite{lecampion2018numerical}. Phase-field models avoid these difficulties and are now widely used to simulate fracture. They replace the crack by a diffuse damage band whose width is set by a length scale~\cite{francfort1998revisiting,bourdin2000numerical,miehe2010phase}, so that cracks initiate, grow, and merge as part of the energy minimization. However, the total energy functional is not jointly convex in the displacement and phase field, although it is convex in each field when the other is held fixed~\cite{miehe2010phase,farrell2017linear}. Staggered solvers exploit this separate convexity at the cost of many passes near fracture~\cite{farrell2017linear,storvik2021accelerated}, whereas the standard Newton method applied to the monolithic system often fails to converge during unstable crack growth. Alternative nonlinear solvers are therefore used, such as modified Newton, quasi-Newton, and arc-length methods, often combined with line search, and many implementations activate them adaptively when needed~\cite{gerasimov2016line,wick2017modified,bharali2022robust,wu2020bfgs,kristensen2020phase,ramos2025phase,heinzmann2026iterative}.

The choice of a solution scheme becomes harder still when other physical processes are coupled to fracture. Chemical processes enter phase-field models through species transport and reaction-driven changes of the material properties, and the solution schemes used for them differ across studies. For example, hydrogen-assisted cracking has been computed with a single-pass staggered scheme lagged by one increment~\cite{martinez2018}, stress-corrosion cracking with a Newton monolithic scheme on a block-diagonal tangent~\cite{cui2021phase}, and electrode fracture with a partially staggered scheme run once per increment~\cite{miehe2016battery}. For calcite dissolution, Schuler et al.~\cite{schuler2020chemo} used a single-pass staggered scheme, lagging the cross-field terms by one increment. Ventura and Borja~\cite{ventura2026phase} instead used a Newton monolithic scheme with the full tangent of displacement, phase field, and porosity, as Borja et al.~\cite{borja2023constitutive} had earlier done for a gradient-enhanced damage formulation. Systematic investigations of such schemes are scarce. Jin and Svolos~\cite{jin2027monolithic} contrasted monolithic, fully staggered, and partially staggered schemes for thermo-mechanical fracture and found that a grouped sub-problem is not necessarily convex.

Fluid-driven fracture poses a different difficulty that stems from the coupling between deformation and flow. Through the Biot coupling~\cite{biot1941general,coussy2004poromechanics}, the displacement and pore pressure form a saddle-point problem. Their discretization must therefore be stable~\cite{white2008stabilized}, and their sequential solution must be split with care to converge~\cite{kim2011stability}. In addition, published formulations treat the pressure terms of the poroelastic energy differently. Some degrade them with the phase field, and others do not~\cite{you2023poroelastic,li2026revisiting}, and the choice changes the crack driving force and the coupling between the fields. The schemes adopted for hydraulic phase-field fracture vary accordingly. Miehe and Mauthe~\cite{miehe2016phase} grouped the displacement and pressure into one sub-problem and updated the phase field in a separate step, with either a single pass or repeated passes per increment. Chukwudozie et al.~\cite{chukwudozie2019variational} separated the phase field by alternate minimization and iterated displacement and pressure with a modified fixed-stress split. Navidtehrani et al.~\cite{navidtehrani2025phase} cast monolithic, staggered, and mixed schemes as variants of one Newton loop. 

With flow and chemistry combined, all four fields are coupled. The Darcy flux advects the dissolved CO$_2$, dissolution weakens the skeleton and changes the porosity, and the fracture alters the permeability. Guo and Na~\cite{guo2023reactive} simulated chemo-assisted cracking of saturated sandstone with an iterated partially staggered scheme in which displacement and pressure were solved together. Mollaali et al.~\cite{mollaali2025variational} iterated displacement, phase field, pressure, and transport in a multi-pass staggered loop and computed the reactions with PHREEQC~\cite{parkhurst2013} once per time step after convergence. Clavijo et al.~\cite{clavijo2022coupled} coupled phase-field fracture with reactive transport in poroelastic media with an iterated partially staggered scheme, solving displacement and pressure together and computing the reactions with PHREEQC. Since the studies usually adopt one solver scheme with different formulations and codes, they cannot reveal how much of the computed response, or of its cost, is due to the solver. Alaleeli et al.~\cite{alaleeli2026} took a first step toward such an assessment. They compared five monolithic and staggered schemes for dissolution-driven fracture within one implementation, together with new measures of convergence robustness. Their model, however, did not include fluid flow, so the chemo-hydro-mechanical problem has not yet been investigated. This study provides the first such investigation.

This study addresses the question: \textbf{\textit{which scheme solves a strongly coupled chemo-hydro-mechanical phase-field fracture problem most accurately, efficiently, and robustly?}} It extends the earlier work~\cite{alaleeli2026} by adding fluid flow, which gives a four-field model of the displacement, pore pressure, CO$_2$ concentration, and phase field, implemented in the open-source finite-element library deal.II~\cite{dealii}. The hydro-mechanical Jacobian blocks are derived analytically. The model combines the poroelastic energy of You and Yoshioka~\cite{you2023poroelastic}, a strain-based fracture permeability~\cite{zhang2023}, and the calcite-dissolution and chemical-damage model of Schuler et al.~\cite{schuler2020chemo}. The CO$_2$ is transported by advection, dispersion, and stress-assisted flux. The set of schemes is also wider than in the earlier work, and seven schemes are investigated,
\begin{itemize}[leftmargin=5mm]
  \item Case~1: single-pass staggered,
  \item Case~2: multi-pass staggered,
  \item Case~3: mixed staggered,
  \item Case~4: partially staggered, with displacement and pressure grouped,
  \item Case~5: partially staggered, with displacement and phase field grouped,
  \item Case~6: L-BFGS monolithic,
  \item Case~7: Newton monolithic.
\end{itemize}
The model is first verified against the pressure distribution in a single crack~\cite{you2023poroelastic} and Sneddon's pressurized crack~\cite{sneddon1969crack}. We then evaluate the performance of each scheme on simple tension, simple shear, and the dissolution-assisted hydraulic fracture problem of Clavijo et al.~\cite{clavijo2022coupled}. In tension and shear, simulations with flow or chemistry switched off are used to assess the effect of each coupling. The evaluation spans accuracy, cost, and robustness. Accuracy is measured by the relative difference in a characteristic quantity for each problem: the failure displacement, peak force, or final source pressure. Cost is measured by the wall-clock time and the nonlinear and linear iteration counts, and robustness by the completion ratio and the iteration-burst factors.

The remainder of the paper is organized as follows. Section~\ref{sec:model} presents the multiphysics model, and Section~\ref{sec:implementation} describes its discretization, the seven solution schemes, and the evaluation metrics. Section~\ref{sec:examples} verifies the model and evaluates the schemes on three problems. Section~\ref{sec:conclusions} assesses the schemes across the problems and summarizes the conclusions. The Jacobian blocks and the solver settings are given in \ref{app:jacobian} and~\ref{app:solver_settings}.
\FloatBarrier
\section{Multiphysics Model and Governing Equations}
\label{sec:model}
\begin{figure}[t!]
  \centering
  \includegraphics[width=0.65\linewidth]{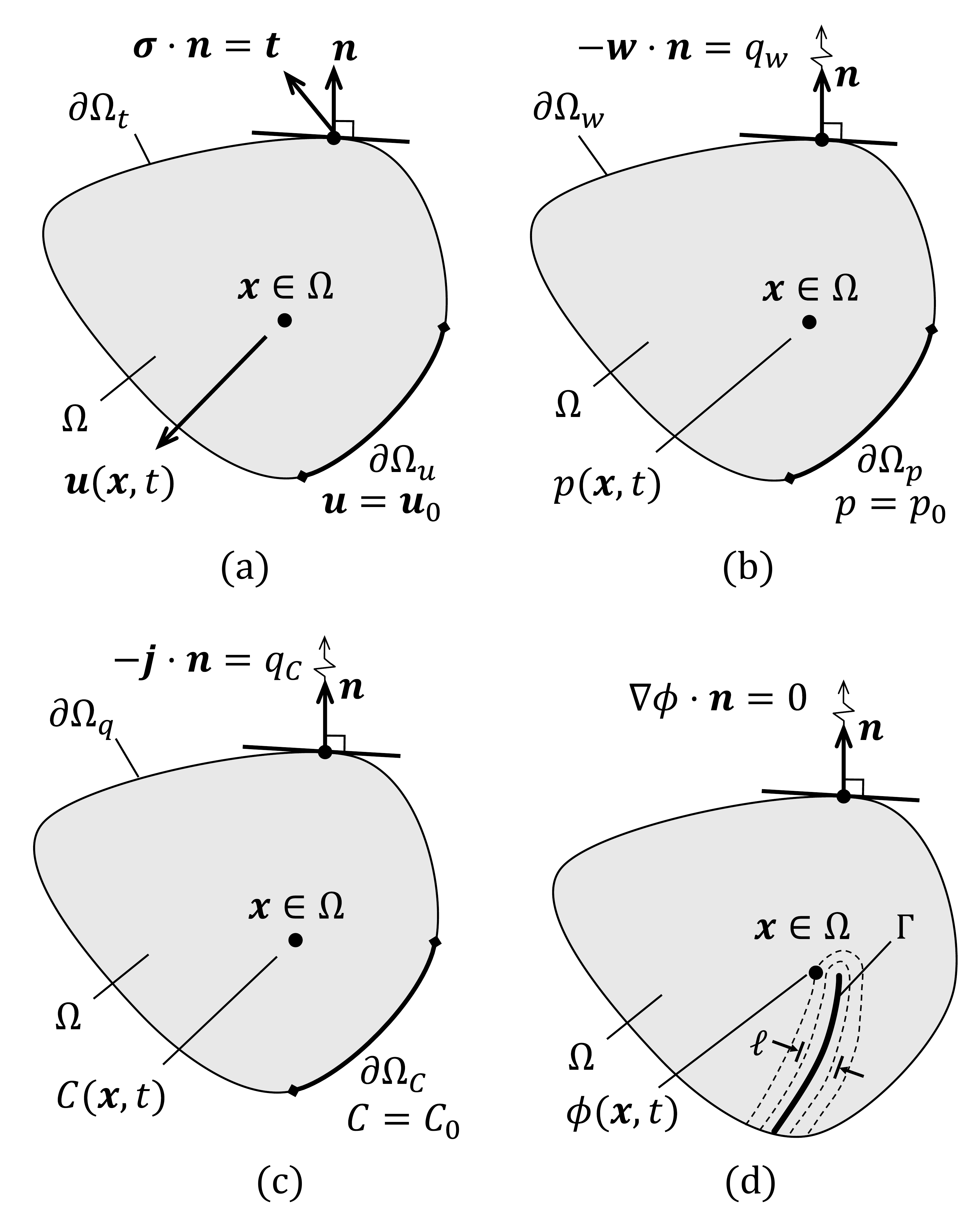}
  \caption{Schematic representation of the four-field boundary value problem: (a) displacement, (b) fluid flow, (c) CO$_2$ transport, and (d) phase-field.}
  \label{fig:physics}
\end{figure}

This section presents the formulation that describes the interplay of deformation, fracture, fluid flow, and calcite dissolution in a saturated porous rock. The hydro-mechanical and phase-field parts of the model are energy-based. Stress, pore pressure, and crack driving force all follow from a single poroelastic energy~\cite{you2023poroelastic}. The chemical part is phenomenological and is added to this energy, following Schuler et al.~\cite{schuler2020chemo}. Calcite dissolution is a rate-controlled, irreversible process described by empirical rate laws calibrated against experiments. It therefore enters the model through the porosity and through a chemical damage that weights the stored energy, rather than through the energy itself. The rock occupies a domain $\Omega \subset \mathbb{R}^{n_d}$, where $n_d$ is the spatial dimension, with boundary $\partial \Omega$ and outward unit normal $\mathbf{n}$ (Fig.~\ref{fig:physics}). Its state is described by four primary fields: the displacement $\mathbf{u}$, the pore pressure $p$, the concentration $C$ of dissolved CO$_2$, measured per unit volume of pore fluid, and the phase-field $\phi$ describing fracture. The deformation is assumed small. The strain tensor $\bm{\epsilon}$ is therefore the symmetric part of the displacement gradient,
\begin{equation}
\bm{\epsilon} = \frac{1}{2} \left( \nabla \mathbf{u} + \nabla \mathbf{u}^\mathrm{T} \right)
\label{eq:strain}
\end{equation}
Each field is subject to its own boundary conditions, shown in Fig.~\ref{fig:physics}.
\FloatBarrier

\subsection{Phase-Field Representation of Fracture}
\label{sec:phase_field}
In the variational approach to fracture of Francfort and Marigo~\cite{francfort1998revisiting}, the total energy of an elastic body containing a crack $\Gamma$ is the sum of the stored strain energy and the energy needed to create the crack surface,
\begin{equation}
\mathcal{E}(\mathbf{u}, \Gamma) = \int_{\Omega \setminus \Gamma} \psi_0(\bm{\epsilon})\, \mathrm{d}V + \int_{\Gamma} G_c\, \mathrm{d}S
\label{eq:griffith_energy}
\end{equation}
where $\psi_0$ is the elastic strain energy density of the intact material and $G_c$ is the critical energy release rate. Explicitly tracking the crack surface $\Gamma$ becomes impractical when cracks branch, merge, or interact with other physical fields. The phase-field method avoids this by smearing the crack over a band of finite width $\phi \in [0,1]$, where $0$ is intact material and $1$ is fully broken material~\cite{bourdin2000numerical,miehe2010phase}. 

The crack surface is approximated by a volume integral,
\begin{equation}
    \int_\Gamma \mathrm{d}S \approx \int_\Omega \gamma(\phi, \nabla \phi) \, \mathrm{d}V
    \label{eq:crack_density}
\end{equation}
where $\gamma$ is the crack surface density. Two crack densities are considered: the Ambrosio--Tortorelli models AT1 and AT2. The AT1 density is linear in $\phi$ and has an elastic threshold, whereas the AT2 density is quadratic in $\phi$ and has none,
\begin{subequations}
\label{eq:crack_density_gamma}
\begin{align}
    \gamma_{\mathrm{AT1}}(\phi, \nabla \phi) &= \frac{3}{8\ell}\left( \phi + \ell^2 |\nabla \phi|^2 \right) \label{eq:crack_density_at1} \\
    \gamma_{\mathrm{AT2}}(\phi, \nabla \phi) &= \frac{\phi^2}{2\ell} + \frac{\ell}{2} |\nabla \phi|^2 \label{eq:crack_density_at2}
\end{align}
\end{subequations}
where $\ell$ is the length scale that controls the width of the smeared crack. The sharp crack is recovered as $\ell \to 0$.  The AT2 density is used unless stated otherwise.

As the crack forms, the material loses its capacity to store elastic energy. This loss is introduced through a quadratic degradation function $g(\phi)$ defined as,
\begin{equation}
g(\phi) = (1 - \phi)^2 + k_{\mathrm{res}}
\label{eq:degradation}
\end{equation}
where $k_{\mathrm{res}} \ll 1$ is a small residual stiffness, set as $k_{\mathrm{res}} = 1\times 10^{-6}$, which keeps the problem well-conditioned in fully broken regions. 

Since fracture is driven by tensile stresses, the degradation function is applied only to the tensile part of the strain energy density of the solid skeleton,
\begin{equation}
\psi(\bm{\epsilon}, \phi) = g(\phi)\, \psi_{0}^+(\bm{\epsilon}) + \psi_{0}^-(\bm{\epsilon})
\label{eq:bulk_energy}
\end{equation}
where $\psi_0^+$ and $\psi_0^-$ are the tensile and compressive parts of $\psi_0$. The crack faces can therefore still carry compression, but do not drive crack growth. The two parts follow from the spectral decomposition of the strain proposed by Miehe et al.~\cite{miehe2010phase},
\begin{equation}
\bm{\epsilon}^{\pm} = \sum_{a=1}^{n_d} \langle \epsilon_a \rangle_{\pm}\, \mathbf{n}_a \otimes \mathbf{n}_a
\label{eq:strain_split}
\end{equation}
where $\bm{\epsilon}^{\pm}$ are the tensile and compressive parts of the strain tensor, and $\epsilon_a$ and $\mathbf{n}_a$ are the principal strains and principal directions. The corresponding parts of the elastic energy density are
\begin{equation}
\psi_0^{\pm} = \frac{\lambda}{2} \langle \mathrm{tr}\, \bm{\epsilon} \rangle_{\pm}^2 + G\, \bm{\epsilon}^{\pm} : \bm{\epsilon}^{\pm}
\label{eq:energy_split}
\end{equation}
where $\lambda$ and $G$ are the drained Lam\'e constants of the rock skeleton, and the Macaulay brackets $\langle \bullet \rangle_\pm = (\bullet \pm |\bullet|)/2$ extract the positive and negative parts of their argument. The phase-field evolution equation is derived in Section~\ref{sec:pf_evolution} once the contribution of the pore fluid has been introduced.

\subsection{Extension to Fractured Porous Media}
\label{sec:poroelasticity}
\subsubsection{Poroelastic Energy and Balance Equations}
\label{Strain Energy Function}
When the phase-field model is applied to a saturated porous medium, the strain energy must also account for the pore fluid. Several forms of this poroelastic energy have been proposed and they differ in how the pressure terms are degraded by the phase-field. Following You and Yoshioka~\cite{you2023poroelastic}, the pressure terms are not degraded explicitly, but instead the fluid energy of Biot's theory~\cite{biot1941general,coussy2004poromechanics} is added to the energy of the skeleton, 
\begin{equation}
W(\bm{\epsilon}, \zeta, \phi) = \psi(\bm{\epsilon}, \phi) + \frac{M(\phi)}{2}\big(  \alpha(\phi)\, \mathrm{tr}\,\bm{\epsilon}- \zeta  \big)^2
\label{eq:poro_energy}
\end{equation}
and the effect of fracture enters through phase-field-dependent Biot parameters, where $W$ is the poroelastic strain energy density, $\zeta$ the variation of fluid content, $\alpha$ the Biot coefficient, and $M$ the Biot modulus. Here $\psi$ is the energy of the drained skeleton, and the second term is the energy stored by the pore fluid~\cite{biot1962mechanics,you2023poroelastic}. 

The stress follows as the derivative of $W$ with respect to the strain,
\begin{equation}
\bm{\sigma} = \frac{\partial W}{\partial \bm{\epsilon}} = \bm{\sigma}' - \alpha\, p\, \bm{I}
\label{eq:sigma}
\end{equation}
where $\bm{\sigma}$ is the Cauchy stress, $\bm{I}$ the second-order identity tensor, and $\bm{\sigma}'$ the effective stress carried by the skeleton. This is Biot's effective stress principle: the pore pressure loads the skeleton isotropically, in proportion to $\alpha$. Similar to the the degraded skeleton energy (\eqref{eq:bulk_energy}), the effective stress is obtained by,
\begin{equation}
\bm{\sigma}' = g(\phi)\,\bm{\sigma}_0^+ + \bm{\sigma}_0^-
\label{eq:sigma_eff}
\end{equation}
where the tensile and compressive stresses of the intact material are
\begin{equation}
\bm{\sigma}_0^{\pm} = \lambda \langle \mathrm{tr}\,\bm{\epsilon} \rangle_{\pm} \bm{I} + 2G\, \bm{\epsilon}^{\pm}
\label{eq:sigma0}
\end{equation}
Similarly, the pore pressure is the derivative of $W$ with respect to the fluid content,
\begin{equation}
p = \frac{\partial W}{\partial \zeta} = M\big( \zeta - \alpha\, \mathrm{tr}\,\bm{\epsilon} \big)
\label{eq:zeta}
\end{equation}
which gives the fluid content in terms of the pressure and the volumetric strain,
\begin{equation}
\zeta = \alpha\, \mathrm{tr}\,\bm{\epsilon} + \frac{p}{M}
\label{eq:zeta_inv}
\end{equation}

The fluid flows through the pore space according to Darcy's law,
\begin{equation}
\label{eq:darcy}
\mathbf{w} = -\frac{\bm{\kappa}}{\mu_f} \left( \nabla p - \rho_f \mathbf{g} \right)
\end{equation}
where $\mathbf{w}$ is the Darcy flux, $\bm{\kappa}$ the permeability tensor (Section~\ref{sec:permeability}), $\mu_f$ the dynamic viscosity of the fluid, $\rho_f$ its density, and $\mathbf{g}$ the gravitational acceleration vector. The balance of linear momentum and the fluid mass balance then give the two governing equations of the fractured porous medium,
\begin{subequations}
\label{eq:poro_pdes}
\begin{align}
    \nabla \cdot \big(\, \bm{\sigma}' - \alpha\, p\, \bm{I} \,\big) &= \mathbf{0} \qquad  \text{in } \Omega \label{eq:poro_pdes_a} \\
    \frac{\partial}{\partial t}\!\left( \alpha\, \mathrm{tr}\,\bm{\epsilon} + \frac{p}{M} \right)
+ \nabla \cdot \mathbf{w} &= q_m \qquad  \text{in } \Omega \label{eq:poro_pdes_b}
\end{align}
\end{subequations}
where $q_m$ is a volumetric fluid source representing injection. Herein, body forces are neglected. The boundary conditions are
\begin{subequations}
\label{eq:poro_bc}
\begin{align}
    \mathbf{u} &= \mathbf{u}_0 \ \text{on } \partial\Omega_u, \qquad
\bm{\sigma}\cdot\mathbf{n} = \mathbf{t} \ \text{on } \partial\Omega_t \label{eq:poro_bc_a} \\
    p &= p_0 \ \text{on } \partial\Omega_p, \qquad
-\mathbf{w}\cdot\mathbf{n} = q_w \ \text{on } \partial\Omega_w \label{eq:poro_bc_b}
\end{align}
\end{subequations}
where $\mathbf{u}_0$ is the prescribed displacement on $\partial\Omega_u$, $\mathbf{t}$ the prescribed traction on $\partial\Omega_t$, $p_0$ the prescribed pressure on $\partial\Omega_p$, and $q_w$ the prescribed inflow on $\partial\Omega_w$ (Fig.~\ref{fig:physics}a,b).

\subsubsection{Phase-Field Dependent Biot Parameters}
\label{Phase-Field Dependent Biot parameters}
When the rock fractures, the poroelastic properties change accordingly. The Biot coefficient is degraded with the same function as the stiffness~\cite{you2023poroelastic,li2026revisiting}. The modulus therefore changes with fracture through $\alpha$,
\begin{subequations}
\label{eq:biot}
\begin{align}
    \alpha(\phi) &= 1 - g(\phi)\,(1 - \alpha_m) \label{eq:biot_a} \\
    \frac{1}{M(\phi)} &= \left\langle \frac{\alpha(\phi) - \Phi_m}{K_s} \right\rangle_+ + \frac{\Phi_m}{K_f} \label{eq:biot_b}
\end{align}
\end{subequations}
where $\alpha_m$ is the Biot coefficient of the intact rock, $\Phi_m$ the porosity of the rock matrix, and $K_s$ and $K_f$ the bulk moduli of the solid grains and of the fluid. As the crack opens, $\alpha \to 1$. The pore pressure then acts on the full crack faces, and a pressurized crack opens correctly~\cite{you2023poroelastic}.

\subsection{Phase-Field Evolution Equation}
\label{sec:pf_evolution}
The crack advances when the energetic driving force balances the material's resistance to fracture~\cite{miehe2010phase,suh2021asynchronous}. The resistance $\mathcal{R}^c$ is the variational derivative of the fracture work $G_c \gamma$,
\begin{equation}
    \mathcal{R}^c = \frac{\delta (G_c \gamma)}{\delta \phi} =
    \begin{cases}
    \dfrac{3G_c}{8\ell} \left( 1 - 2\ell^2 \nabla^2 \phi \right) & \text{(AT1)} \\[8pt]
    \dfrac{G_c}{\ell} \left( \phi - \ell^2 \nabla^2 \phi \right) & \text{(AT2)}
    \end{cases}
\label{eq:resistance}
\end{equation}
and the driving force $\mathcal{Y}$ is the energy released by the degradation of the poroelastic energy $W$ of \eqref{eq:poro_energy} at fixed strain and fluid content. With \eqref{eq:biot}, the derivatives of the Biot coefficient and of the storage coefficient are
\begin{subequations}
\label{eq:biot_derivatives}
\begin{align}
    \frac{\partial \alpha}{\partial \phi} = -\frac{\partial g(\phi)}{\partial \phi}(1-\alpha_m) &=2(1-\phi)(1-\alpha_m) \label{eq:biot_derivatives_a} \\
    \frac{\partial (1/M)}{\partial \phi} &= \frac{1}{K_s}\,\frac{\partial \alpha}{\partial \phi} \label{eq:biot_derivatives_b}
\end{align}
\end{subequations}
where the derivative of $1/M$ vanishes when $\alpha < \Phi_m$. The driving force therefore reads
\begin{equation}
    \mathcal{Y} = -\frac{\partial W}{\partial \phi}
    = 2(1 - \phi)\, \psi_0^+
    + \frac{p^2}{2}\, \frac{\partial (1/M)}{\partial \phi}
    + p\, \frac{\partial \alpha}{\partial \phi}\, \mathrm{tr}\,\bm{\epsilon}
    = 2(1-\phi)\left[\psi_0^+ + (1-\alpha_m)\left(\frac{p^2}{2K_s} + p\,\mathrm{tr}\,\bm{\epsilon}\right)\right]
\label{eq:driving_force}
\end{equation}
The first term in the bracket is the elastic energy released by the skeleton, and the second is the contribution of the pore fluid. Assuming the AT2 density, crack growth requires $\mathcal{R}^c = \mathcal{Y}$,
\begin{equation}
    \frac{G_c}{\ell} \left(\phi - \ell^2 \nabla^2 \phi \right)
    = 2(1-\phi)\left[\psi_0^+ + (1-\alpha_m)\left(\frac{p^2}{2K_s} + p\,\mathrm{tr}\,\bm{\epsilon}\right)\right]
    \label{eq:pf_balance}
\end{equation}
To ensure irreversibility, the bracket is replaced by the history variable $\mathcal{H}$, its largest value reached at each point $\mathbf{x}$ up to the current time $t$,
\begin{equation}
    \mathcal{H}(\mathbf{x}, t) = \max_{\tau \in [0,t]} \left[\psi_0^+ + (1-\alpha_m)\left(\frac{p^2}{2K_s} + p\,\mathrm{tr}\,\bm{\epsilon}\right)\right](\mathbf{x}, \tau)
    \label{eq:history_variable}
\end{equation}
The phase-field equation therefore reads
\begin{equation}
    \frac{G_c}{\ell} \left(\phi - \ell^2 \nabla^2 \phi \right) + \eta\,\dot{\phi}
    - 2(1-\phi)\, \mathcal{H} = 0 \quad \text{in } \Omega
    \label{eq:phase_field_mech}
\end{equation}
complemented by a homogeneous Neumann condition on the boundary,
\begin{equation}
\nabla \phi \cdot \mathbf{n} = 0 \quad \text{on } \partial\Omega
\label{eq:phase_field_bc}
\end{equation}

A viscous resistance $\eta\,\dot{\phi}$ was added to this balance to regularize the evolution in time, where $\eta \geq 0$ is the phase-field viscosity and $\dot{\phi}$ is the rate of the phase-field. Negligible values of $\eta$ have been used to numerically stabilize the solving process previously~\cite{miehe2010phase}. Moreover, for examples with pre-existing cracks, they are introduced by prescribing $\phi = 1$ on the seeded crack region (Fig.~\ref{fig:physics}d), following \cite{loiseau2025introduce}.

\subsection{Fracture Permeability}
\label{sec:permeability}
Fractures open a preferential path for fluid, and their effect on flow enters the model through permeability. In this study, the permeability follows the empirical strain-driven law of Zhang et al.~\cite{zhang2023}, which builds on the stress-driven law of Mobasher et al.~\cite{mobasher2018thermo}. The permeability increases with the tensile strain, and the enhancement is distributed over the two coordinate directions according to the principal strain direction,
\begin{subequations}
\label{eq:permeability}
\begin{align}
\bm{\kappa}&=\begin{bmatrix}
    \kappa_{xx} & \kappa_{xy} \\
    \kappa_{xy} & \kappa_{yy} 
\end{bmatrix}\\
    \kappa_{xx} &= \kappa_0 \left( 1 + E_\kappa\, \cos\theta \right), \qquad \kappa_{yy} = \kappa_0 \left( 1 + E_\kappa\, \sin\theta \right), \qquad \kappa_{xy} = 0 \label{eq:permeability_a} \\
    E_\kappa &= b_1 \langle \epsilon_1 \rangle_+^{b_2}, \qquad \theta = \frac{1}{2} \arctan \frac{2\epsilon_{xy}}{\epsilon_{xx} - \epsilon_{yy}} \label{eq:permeability_b}
\end{align}
\end{subequations}
where $\kappa_0$ is the permeability of the intact rock, $E_\kappa$ the permeability enhancement, $\epsilon_1$ the major principal strain, $\theta$ the principal strain angle, and $b_1$ and $b_2$ calibration constants. Similar to damage, the permeability is assumed irreversible. The permeability of a crack therefore does not decrease when the crack partially closes.

For the verification examples in Section~\ref{sec:verification}, the aperture-based cubic law~\cite{witherspoon1980validity} based on the phase-field form~\cite{miehe2015minimization,miehe2016phase} is used instead. It superposes an isotropic matrix permeability and a crack-parallel enhancement that grows with the square of the crack aperture,
\begin{equation}
\bm{\kappa} = \kappa_0\, \bm{I}
+ \phi^{\xi}\, \frac{\omega^2}{12}
\left( \bm{I} - \bm{n}_\Gamma \otimes \bm{n}_\Gamma \right)
\label{eq:cubic_law}
\end{equation}
where $\xi$ is an exponent that localizes the enhancement to the crack, $\bm{n}_\Gamma$ is the unit crack normal, taken as the eigenvector of the largest principal strain, and $\omega$ is the crack aperture, estimated from the volumetric strain,
\begin{equation}
\omega = h\, \mathrm{tr}\,\bm{\epsilon}
\label{eq:aperture}
\end{equation}
where $h$ is the characteristic element size.

\subsection{Calcite Dissolution and Chemical Damage}
\label{sec:dissolution}
\subsubsection{Chemical Reaction Model}
Unlike the energy-based fields of the previous subsections, the chemistry is described phenomenologically. Following Schuler et al.~\cite{schuler2020chemo}, a reduced single-species model is adopted. Dissolved CO$_2$ acidifies the pore fluid through 
\begin{equation}
\text{H}_2\text{O} + \text{CO}_2 \rightleftharpoons \text{H}_2\text{CO}_3, \qquad
\text{H}_2\text{CO}_3 \rightleftharpoons \text{HCO}_3^- + \text{H}^+, \qquad
\text{HCO}_3^- \rightleftharpoons \text{CO}_3^{2-} + \text{H}^+
\label{eq:acid_reactions}
\end{equation}
Under the acidic conditions considered, the second dissociation is neglected. With water dissociation and charge neutrality, the hydrogen ion concentration and the pH follow as
\begin{equation}
[\text{H}^+] = \sqrt{K_w + K_h K_{\mathrm{a1}}\, C}, \qquad \text{pH} = -\log_{10}[\text{H}^+]
\label{eq:pH}
\end{equation}
where $K_w = 10^{-14}$ is the ion product of water, $K_h$ is the hydration constant, and $K_{\mathrm{a1}}$ is the first dissociation constant. Calcite dissolution is represented by
\begin{equation}
\text{CaCO}_3\,(\text{s}) + \text{CO}_2\,(\text{aq}) + \text{H}_2\text{O}\,(\text{l}) \rightleftharpoons \text{Ca}^{2+}\,(\text{aq}) + 2\,\text{HCO}_3^-\,(\text{aq})
\label{eq:calcite_reaction}
\end{equation}
with the fitted pH-dependent rate~\cite{holzheid2016dissolution,schuler2020chemo},
\begin{equation}
\log_{10} R_{\mathrm{Ca}} = 0.056\,\text{pH}^2 - 1.0218\,\text{pH} - 1.4878
\label{eq:dissolution_rate}
\end{equation}
The pore fluid is assumed to be initially in equilibrium with calcite. Only the excess rate induced by CO$_2$ therefore drives dissolution. Since $R_{\mathrm{Ca}}$ is defined per unit reactive surface area, the rate of dissolution-induced porosity increase is
\begin{equation}
\dot{\Phi}_T = \big[ R_{\mathrm{Ca}}(\mathrm{pH}) - R_{\mathrm{Ca}}(\mathrm{pH}_0) \big]\, A\, \bar{V}_{\mathrm{cal}}
\label{eq:porosity_rate}
\end{equation}
where $\mathrm{pH}_0$ is the pH of the pore fluid without CO$_2$, given by \eqref{eq:pH} with $C = 0$, $A$ is the reactive area per unit bulk volume, and $\bar{V}_{\mathrm{cal}}$ is the molar volume of calcite. The reactive area depends on the reaction progress $X$, defined as the dissolved fraction of the initial calcite,
\begin{equation}
X = \frac{n_{\mathrm{diss}}}{n_0}
\label{eq:X}
\end{equation}
where $n_{\mathrm{diss}}$ and $n_0$ are the dissolved and initial amounts of calcite per unit bulk volume. Thus, $X = 0$ initially and $X = 1$ when the calcite is exhausted. Since the dissolved calcite volume becomes pore space, $\Phi_T = n_{\mathrm{diss}}\bar{V}_{\mathrm{cal}} = X\,\Phi_{\mathrm{cal},0}$, where $\Phi_{\mathrm{cal},0} = n_0\bar{V}_{\mathrm{cal}}$ is the initial calcite volume fraction. The reactive area evolves with $X$ according to Khinast et al.~\cite{khinast1996decomposition},
\begin{equation}
\frac{A}{A_0} = (1 - X)^{a_s}\left[1 - c_s\ln(1-X)\right]^{b_s}
\label{eq:area}
\end{equation}
where $A_0$ is the initial reactive area, $c_s = 37$, $a_s = 1.7$, and $b_s = 0.69$. Subsequently, the accumulated porosity increase is mapped to chemical damage through
\begin{equation}
d^{\mathrm{che}} = 1 - \exp\left(-r\,\Phi_T\right)
\label{eq:chem_damage}
\end{equation}
where $r$ is a material parameter. Since precipitation is not considered, $\Phi_T$ and $d^{\mathrm{che}}$ can only increase. As in Schuler et al.~\cite{schuler2020chemo}, the reaction acts on the solid only and does not consume the dissolved CO$_2$.

\subsubsection{Coupling Chemical Effects to Other Fields}

Dissolution couples back to the fields of the previous subsections in three ways. First, it increases the porosity of the rock matrix, which enters the storage of the medium in \eqref{eq:biot},
\begin{equation}
\label{eq:matrix_porosity}
\Phi_m = \Phi_0 + \Phi_T
\end{equation}
Second, it degrades the skeleton stiffness. Since dissolution removes load-bearing mineral regardless of the stress state, the chemical damage multiplies the whole skeleton energy of \eqref{eq:bulk_energy}, and hence the effective stress of \eqref{eq:sigma_eff},
\begin{subequations}
\label{eq:sigma_chem}
\begin{align}
    \psi &= (1 - d^{\mathrm{che}}) \left[ g(\phi)\, \psi_0^+ + \psi_0^- \right] \label{eq:sigma_chem_a} \\
    \bm{\sigma}' &= (1 - d^{\mathrm{che}}) \left[ g(\phi)\,\bm{\sigma}_0^+ + \bm{\sigma}_0^- \right] \label{eq:sigma_chem_b}
\end{align}
\end{subequations}
Third, the same factor reduces the elastic part of the crack driving force, and the history variable Eqn.~\originaleqref{eq:history_variable} is replaced by,
\begin{equation}
    \mathcal{H}(\mathbf{x}, t) = \max_{\tau \in [0,t]} \left[(1-d^{\mathrm{che}})\,\psi_0^+ + (1-\alpha_m)\left(\frac{p^2}{2K_s} + p\,\mathrm{tr}\,\bm{\epsilon}\right)\right](\mathbf{x}, \tau)
    \label{eq:history_chem}
\end{equation}
The factor $(1-d^{\mathrm{che}})$ thus acts as a weight that decreases monotonically as the rock dissolves.

%-----------------------------------------------------------------------------
\subsection{CO$_2$ Transport}
\label{sec:co2_transport}
Similar to the reaction model, the transport of dissolved CO$_2$ is not derived from the poroelastic energy. It follows from a mass balance with phenomenological flux laws, which combine advection by the moving pore fluid, diffusion, hydrodynamic dispersion, and stress-assisted drift. Since $C$ is measured per unit volume of pore fluid, the amount of CO$_2$ per unit volume of rock is $\Phi_f C$, where $\Phi_f$ is the current porosity. As the rock is saturated, $\Phi_f$ equals the volume fraction of pore fluid. The deformation state expands or contracts the pores, and the resulting change in fluid volume per unit volume of rock is the fluid content $\zeta$ (\eqref{eq:zeta_inv}). Since water compressibility is negligible, $\zeta$ is effectively the change in pore volume. The current porosity is therefore the matrix porosity increased by $\zeta$~\cite{coussy2004poromechanics},
\begin{equation}
\Phi_f = \Phi_m + \zeta
\label{eq:transport_porosity}
\end{equation}
As in Mollaali et al.~\cite{mollaali2025variational}, the CO$_2$ mass balance is written in conservative form,
\begin{equation}
\frac{\partial (\Phi_f C)}{\partial t} + \nabla \cdot \mathbf{j} = C_{\mathrm{in}}\, q_m \quad \text{in } \Omega
\label{eq:transport}
\end{equation}
where $\mathbf{j}$ is the CO$_2$ flux and $C_{\mathrm{in}}$ is the concentration of the injected fluid. The flux reads
\begin{equation}
\mathbf{j} = C\,\mathbf{w} - \Phi_f\, \bm{D}_h\, \nabla C + \Phi_f\,\frac{D \bar{V}}{R T_0}\, C\, \nabla \sigma_H
\label{eq:flux}
\end{equation}
The first term is advection by the Darcy flux, the second is diffusion and dispersion within the pore fluid, and the third is stress-assisted drift (Schuler et al.~\cite{schuler2020chemo}), analogous to hydrogen transport in metals~\cite{martinez2018}. Here, $\bm{D}_h$ is the hydrodynamic dispersion tensor, $D$ the molecular diffusivity, $\bar{V}$ the partial molar volume of dissolved CO$_2$, $R$ the universal gas constant, $T_0$ the absolute temperature, and $\sigma_H = \mathrm{tr}\,\bm{\sigma}'/3$ the hydrostatic stress of the skeleton. The boundary conditions are
\begin{subequations}
\label{eq:transport_bc}
\begin{align}
    C &= C_0 \ \text{on } \partial\Omega_C \label{eq:transport_bc_a} \\
    -\mathbf{j}\cdot\mathbf{n} &= q_C \ \text{on } \partial\Omega_q \label{eq:transport_bc_b}
\end{align}
\end{subequations}
where $C_0$ is the prescribed boundary concentration, and $q_C$ is the prescribed inflow of CO$_2$ (Fig.~\ref{fig:physics}c).

The hydrodynamic dispersion tensor follows Bear~\cite{bear1972dynamics},
\begin{equation}
\bm{D}_h = D\,\bm{I} + a_T |\bm{v}_s|\, \bm{I}
+ (a_L - a_T) \frac{\bm{v}_s \otimes \bm{v}_s}{|\bm{v}_s|}
\label{eq:dispersion}
\end{equation}
where $a_L$ and $a_T$ are the longitudinal and transverse dispersivities, and $\bm{v}_s = \mathbf{w}/\Phi_f$ is the pore velocity.

The molecular diffusivity increases with dissolution and with fracture, and is taken as the larger of the two contributions~\cite{schuler2020chemo},
\begin{equation}
D = \max\left( D_p + D_0\,\Phi_e^2,\;\; D_p + D_0 \left[ 1 - \frac{1}{1 + (\phi/\phi_{\mathrm{cr}})^{n_\phi}} \right] \right)
\label{eq:diffusivity}
\end{equation}
where $D_p$ is the diffusivity of the intact rock, $D_0$ the diffusivity in free water, $\phi_{\mathrm{cr}} = 0.4$, $n_\phi = 5$, and $\Phi_e$ is the connected porosity of Navarre-Sitchler et al.~\cite{navarre2009evolution},
\begin{equation}
\Phi_e =
\begin{cases}
0, & \Phi_f \le \Phi_c \\
a_e\,\big(\Phi_f - \Phi_c\big)^{\beta_e}, & \Phi_f > \Phi_c
\end{cases}
\label{eq:eff_porosity}
\end{equation}
with $a_e = 2.4$, $\beta_e = 0.9$, and the percolation threshold $\Phi_c$ equal to the initial porosity $\Phi_0$.

\FloatBarrier
%---------------------------------------------------------------%
\section{Numerical Implementation}
\label{sec:implementation}
%---------------------------------------------------------------%
\begin{summarybox}[!t]
\centering
\scalebox{0.90}{%
\begin{minipage}{1.12\textwidth}
\begin{mdframed}[
    linewidth=0.8pt,
    linecolor=black,
    backgroundcolor=white,
    roundcorner=2pt,
    innertopmargin=10pt,
    innerbottommargin=10pt,
    innerleftmargin=14pt,
    innerrightmargin=14pt
]

\noindent\textbf{1. Governing equations in $\Omega$:}
\begin{align*}
    \nabla \cdot \big[ \bm{\sigma}' - \alpha p \bm{I} \big] &= \mathbf{0} \\[3pt]
    \frac{\partial}{\partial t}\!\left[\alpha\,\mathrm{tr}\,\bm{\epsilon} + \frac{p}{M}\right]
    + \nabla\cdot\mathbf{w} &= q_m \\[3pt]
    \frac{\partial (\Phi_f C)}{\partial t} + \nabla\cdot\Big[C\mathbf{w}
    - \Phi_f\bm{D}_h\nabla C
    + \Phi_f\tfrac{D\bar{V}}{RT_0} C \nabla\sigma_H\Big] &= C_{\mathrm{in}}\, q_m \\[3pt]
            \frac{G_c}{\ell}\left(\phi - \ell^2 \nabla^2\phi\right) + \eta\,\dot{\phi} - 2(1-\phi)\,\mathcal{H} &= 0 
\end{align*}

\noindent\textbf{2. Boundary conditions:}
\begin{align*}
    \mathbf{u} &= \mathbf{u}_0 \;\text{on}\; \partial\Omega_u, & \quad
    \bm{\sigma}\cdot\mathbf{n} &= \mathbf{t} \;\text{on}\; \partial\Omega_t \\
    p &= p_0 \;\text{on}\; \partial\Omega_p, & \quad
    -\mathbf{w}\cdot\mathbf{n} &= q_w \;\text{on}\; \partial\Omega_w \\
    C &= C_0 \;\text{on}\; \partial\Omega_C, & \quad
    {-\mathbf{j}\cdot\mathbf{n}} &= q_C \;\text{on}\; \partial\Omega_q \\
    \nabla\phi\cdot\mathbf{n} &= 0 \;\text{on}\; \partial\Omega
\end{align*}

\noindent\textbf{3. Initial conditions:}
\begin{align*}
    \mathbf{u} &= \mathbf{0}, \quad p = 0, \quad C = C_{\mathrm{init}}(\mathbf{x}), \quad
    \phi = \begin{cases} 1 & \text{on the seeded crack} \\ 0 & \text{elsewhere} \end{cases}, \quad
    \mathcal{H} = 0, \quad \Phi_T = 0
\end{align*}
\noindent Note: $p$ is the excess pressure over the initial state.

\noindent\textbf{4. Internal state variables:}
\begin{align*}
        \mathcal{H} &= \max_{\tau \in [0,t]} \Big[(1-d^{\mathrm{che}})\,\psi_0^+ + (1-\alpha_m)\Big(\tfrac{p^2}{2K_s} + p\,\mathrm{tr}\,\bm{\epsilon}\Big)\Big] &\qquad
    \text{(History variable)} \\[3pt]
    \dot{\Phi}_T &= \big[R_{\mathrm{Ca}}\big(\mathrm{pH}(C)\big) - R_{\mathrm{Ca}}(\mathrm{pH}_0)\big]\,A\,\bar{V}_{\mathrm{cal}} &\qquad
    \text{(Dissolution porosity)} \\[3pt]
    A &= A_0 (1 - X)^{a_s}\left[1 - c_s\ln(1-X)\right]^{b_s}, \quad X = n_{\mathrm{diss}}/n_0 &\qquad
    \text{(Reactive area, reaction progress)} \\[3pt]
    d^{\mathrm{che}} &= 1 - e^{-r\,\Phi_T} &\qquad
    \text{(Chemical damage)}
\end{align*}

\noindent\textbf{5. Constitutive relations and closures:}
\begin{align*}
    \bm{\sigma}' &= (1-d^{\mathrm{che}})\big[g(\phi)\,\bm{\sigma}_0^+ + \bm{\sigma}_0^-\big], &
    \mathbf{w} &= -\tfrac{\bm{\kappa}}{\mu_f}\left(\nabla p - \rho_f \mathbf{g}\right) \\[3pt]
    \alpha &= 1 - g(\phi)(1-\alpha_m), &
    \tfrac{1}{M} &= \Big\langle\tfrac{\alpha-\Phi_m}{K_s}\Big\rangle_+ + \tfrac{\Phi_m}{K_f} \\[3pt]
    \zeta &= \alpha\,\mathrm{tr}\,\bm{\epsilon} + \tfrac{p}{M}, &
    \Phi_m &= \Phi_0 + \Phi_T, \quad \Phi_f = \Phi_m + \zeta \\[3pt]
    g(\phi) &= (1-\phi)^2 + k_{\mathrm{res}}, &
    \bm{\kappa},\ \bm{D}_h,\ D &: \text{Eqns.}~\originaleqref{eq:permeability}, \originaleqref{eq:dispersion}, and~\originaleqref{eq:diffusivity}
\end{align*}

\end{mdframed}
\end{minipage}%
}%
\caption{Summary of the model: (1) governing equations, (2) boundary conditions, (3) initial conditions, (4) internal state variables, and (5) constitutive relations.}
\label{box:summary}
\end{summarybox}
This section describes how the boundary value problem, summarized in Box~\ref{box:summary}, is solved. The weak form of the governing equations is derived first, followed by its discretization in time and space, the structure of the residuals and Jacobian, and the seven coupled solution schemes. The section closes with the line search, the time-step control, and the framework used to evaluate the schemes. The resulting formulation is implemented in the open-source finite-element library deal.II~\cite{dealii} (version~9.7.1), with the parallel linear algebra and algebraic multigrid of Trilinos~\cite{heroux2005overview}.

\subsection{Weak Formulation}
\label{sec:weak_form}
Let $\delta\mathbf{u}$, $\delta p$, $\delta C$, and $\delta\phi$ denote test functions. Multiplying Eqns.~\originaleqref{eq:poro_pdes_a}, \originaleqref{eq:poro_pdes_b}, \originaleqref{eq:transport}, and~\originaleqref{eq:phase_field_mech} by these functions, integrating by parts, and applying the natural boundary conditions gives
\begin{subequations}
\label{eq:weak}
\begin{equation}
\int_\Omega \delta\bm{\epsilon} : \big( \bm{\sigma}' - \alpha\, p\, \bm{I} \big)\, \mathrm{d}\Omega
- \int_{\partial\Omega_t} \delta\mathbf{u} \cdot \mathbf{t}\, \mathrm{d}S = 0,
\label{eq:weak_u}
\end{equation}
\begin{equation}
\int_\Omega \left[ \delta p\, \dot{\zeta}
+ \nabla\delta p \cdot \frac{\bm{\kappa}}{\mu_f} \left( \nabla p - \rho_f \mathbf{g} \right)
- \delta p\, q_m \right] \mathrm{d}\Omega
- \int_{\partial\Omega_w} \delta p\, q_w\, \mathrm{d}S = 0,
\label{eq:weak_p}
\end{equation}
\begin{equation}
\int_\Omega \left[ \delta C\, \frac{\partial (\Phi_f C)}{\partial t}
- \nabla\delta C \cdot \mathbf{j}
- \delta C\, C_{\mathrm{in}}\, q_m \right] \mathrm{d}\Omega
- \int_{\partial\Omega_q} \delta C\, q_C\, \mathrm{d}S = 0,
\label{eq:weak_c}
\end{equation}
\begin{equation}
\int_\Omega \Big[ G_c \ell\, \nabla\delta\phi \cdot \nabla\phi
+ \delta\phi \Big( \frac{G_c}{\ell}\, \phi + \eta\, \dot{\phi}
- 2(1-\phi)\, \mathcal{H} \Big) \Big] \mathrm{d}\Omega = 0.
\label{eq:weak_d}
\end{equation}
\end{subequations}
\eqref{eq:weak_d} is written for the AT2 density. For AT1, its first two terms are replaced by $\frac{3G_c\ell}{4}\nabla\delta\phi\cdot\nabla\phi + \frac{3G_c}{8\ell}\,\delta\phi$.

\subsection{Temporal and Spatial Discretization}
\label{sec:discretization}
The time derivatives in Eqns.~\originaleqref{eq:weak_p}--\originaleqref{eq:weak_d} are integrated with the generalized trapezoidal rule. For a quantity $y$, over the increment from $t^n$ to $t^{n+1} = t^n + \Delta t$, where the superscript $n$ denotes the last converged increment,
\begin{equation}
\dot{y}^{n+1} = \frac{y^{n+1} - y^n}{\vartheta\,\Delta t} - \frac{1-\vartheta}{\vartheta}\, \dot{y}^n, \qquad \vartheta \in (0, 1]
\label{eq:backward_euler}
\end{equation}
with the fully implicit backward Euler choice $\vartheta = 1$ in all simulations. The fluid content and the porosity at both instants are evaluated from Eqns.~\originaleqref{eq:zeta_inv} and~\originaleqref{eq:transport_porosity} with the corresponding displacement, pressure, and phase-field. The reaction progress is updated at each integration point as
\begin{equation}
X^{n+1} = X^n + \big[ R_{\mathrm{Ca}}\big(\mathrm{pH}(C^{n+1})\big) - R_{\mathrm{Ca}}(\mathrm{pH}_0) \big]\, A(X^n)\, \frac{\Delta t}{n_0}
\label{eq:X_update}
\end{equation}
The internal variables are committed only when the increment converges. They are restored together with the solution if the time step is cut back.

All analyses are two-dimensional under plane strain. The four fields are fully interpolated with the same bilinear quadrilateral (Q1) shape functions and integrated with a $2\times2$ Gauss rule. With the interpolation and gradient matrices $\bm{N}_u$, $\bm{B}_u$, $\bm{N}_p$, $\bm{B}_p$, $\bm{N}_C$, $\bm{B}_C$, $\bm{N}_\phi$, and $\bm{B}_\phi$, the fields and their variations are approximated by
\begin{subequations}
\label{eq:field_interpolation}
\begin{align}
    \mathbf{u} &= \bm{N}_u \mathbf{u}_e, & \bm{\epsilon} &= \bm{B}_u \mathbf{u}_e, & \delta\mathbf{u} &= \bm{N}_u \delta\mathbf{u}_e, & \delta\bm{\epsilon} &= \bm{B}_u \delta\mathbf{u}_e, \label{eq:field_interpolation_u} \\
    p &= \bm{N}_p \mathbf{p}_e, & \nabla p &= \bm{B}_p \mathbf{p}_e, & \delta p &= \bm{N}_p \delta\mathbf{p}_e, & \nabla\delta p &= \bm{B}_p \delta\mathbf{p}_e, \label{eq:field_interpolation_p} \\
    C &= \bm{N}_C \mathbf{C}_e, & \nabla C &= \bm{B}_C \mathbf{C}_e, & \delta C &= \bm{N}_C \delta\mathbf{C}_e, & \nabla\delta C &= \bm{B}_C \delta\mathbf{C}_e, \label{eq:field_interpolation_c} \\
    \phi &= \bm{N}_\phi \bm{\phi}_e, & \nabla\phi &= \bm{B}_\phi \bm{\phi}_e, & \delta\phi &= \bm{N}_\phi \delta\bm{\phi}_e, & \nabla\delta\phi &= \bm{B}_\phi \delta\bm{\phi}_e, \label{eq:field_interpolation_d}
\end{align}
\end{subequations}
where $\bm{N}_p = \bm{N}_C = \bm{N}_\phi$ and $\bm{B}_p = \bm{B}_C = \bm{B}_\phi$ because of the common interpolation. Sharing the same nodes and integration points lets coupling quantities such as $\alpha$, $M$, $d^{\mathrm{che}}$, and $\sigma_H$ pass between fields without interpolation. The gradient of the hydrostatic stress is obtained by a global $L^2$ projection of the integration-point values of $\sigma_H$ onto a continuous nodal field, which is then differentiated. It is updated at every nonlinear iteration.

\subsection{Residuals and Jacobian Structure}
\label{sec:residuals}
Substituting Eqns.~\originaleqref{eq:field_interpolation} and~\originaleqref{eq:backward_euler} into Eqns.~\originaleqref{eq:weak} gives the element residuals,
\begin{subequations}
\label{eq:residual_blocks}
\begin{align}
    \bm{R}_u ={}& \int_{\Omega^e} \bm{B}_u^\mathrm{T} \big( \bm{\sigma}' - \alpha\, p\, \bm{m} \big)\, \mathrm{d}\Omega
    - \int_{\partial\Omega_t^e} \bm{N}_u^\mathrm{T} \mathbf{t}\, \mathrm{d}S, \label{eq:Ru} \\[4pt]
    \bm{R}_p ={}& \int_{\Omega^e} \Big[ \bm{N}_p^\mathrm{T} \big( \zeta^{n+1} - \zeta^n \big)
    + \Delta t\, \bm{B}_p^\mathrm{T} \frac{\bm{\kappa}}{\mu_f} \big( \nabla p - \rho_f \mathbf{g} \big)
    - \Delta t\, \bm{N}_p^\mathrm{T} q_m \Big] \mathrm{d}\Omega \nonumber \\
        & - \Delta t \int_{\partial\Omega_w^e} \bm{N}_p^\mathrm{T} q_w\, \mathrm{d}S
    + \bm{R}_p^{\mathrm{stab}}, \label{eq:Rp} \\[4pt]
    \bm{R}_C ={}& \int_{\Omega^e} \Big[ \bm{N}_C^\mathrm{T} \frac{\Phi_f^{n+1} C^{n+1} - \Phi_f^n C^n}{\Delta t}
    - \bm{B}_C^\mathrm{T} \mathbf{j}
    - \bm{N}_C^\mathrm{T} C_{\mathrm{in}}\, q_m \Big] \mathrm{d}\Omega \nonumber \\
        & - \int_{\partial\Omega_q^e} \bm{N}_C^\mathrm{T} q_C\, \mathrm{d}S
    + \bm{R}_C^{\mathrm{stab}}, \label{eq:Rc} \\[4pt]
    \bm{R}_\phi ={}& \int_{\Omega^e} \Big[ G_c \ell\, \bm{B}_\phi^\mathrm{T} \nabla\phi
    + \bm{N}_\phi^\mathrm{T} \Big( \frac{G_c}{\ell}\, \phi + \eta\, \frac{\phi - \phi^n}{\Delta t}
    - 2(1-\phi)\, \mathcal{H} \Big) \Big] \mathrm{d}\Omega, \label{eq:Rd}
\end{align}
\end{subequations}
where $\bm{\sigma}'$ is the effective stress in Voigt form and $\bm{m} = [1,\,1,\,0]^\mathrm{T}$ is the Voigt form of the identity. The terms $\bm{R}_p^{\mathrm{stab}}$ and $\bm{R}_C^{\mathrm{stab}}$ stabilize the discretization. The equal-order interpolation of displacement and pressure does not satisfy the Babu\v{s}ka--Brezzi condition. It can therefore produce spurious pressure oscillations in the undrained limit, i.e., when the permeability is low or the time step is small \cite{babuska1971error, brezzi1974existence, babuska1997babuska}. This is prevented by $\bm{R}_p^{\mathrm{stab}}$, the polynomial pressure projection term of White and Borja~\cite{white2008stabilized}. Moreover, transport can be advection-dominated in the crack region, where the seepage velocity is high. This is handled by $\bm{R}_C^{\mathrm{stab}}$, the streamline upwind Petrov--Galerkin (SUPG) term of Brooks and Hughes~\cite{brooks1982streamline}. Both terms are given in~\ref{app:stabilization}.

At nonlinear iteration $k$, the assembled system reads
\begin{equation}
\bm{J}^{(k)} \Delta\bm{x}^{(k)} = -\bm{R}^{(k)}, \qquad \bm{x} = \{ \mathbf{u}, p, C, \phi \}
\label{eq:global_newton_system}
\end{equation}
with the block Jacobian
\begin{equation}
\bm{J} = \frac{\partial \bm{R}}{\partial \bm{x}} =
\begin{bmatrix}
\bm{J}_{uu} & \bm{J}_{up} & \bm{J}_{uC} & \bm{J}_{u\phi} \\
\bm{J}_{pu} & \bm{J}_{pp} & \bm{J}_{pC} & \bm{J}_{p\phi} \\
\bm{J}_{Cu} & \bm{J}_{Cp} & \bm{J}_{CC} & \bm{J}_{C\phi} \\
\bm{J}_{\phi u} & \bm{J}_{\phi p} & \bm{J}_{\phi C} & \bm{J}_{\phi\phi}
\end{bmatrix}
\label{eq:global_jacobian}
\end{equation}
The Jacobian blocks $\bm{J}_{uu}$, $\bm{J}_{up}$, $\bm{J}_{u\phi}$, $\bm{J}_{pu}$, $\bm{J}_{pp}$, $\bm{J}_{p\phi}$, $\bm{J}_{\phi u}$, $\bm{J}_{\phi p}$, $\bm{J}_{\phi\phi}$, and $\bm{J}_{CC}$ are given in~\ref{app:jacobian}. The off-diagonal blocks of the concentration, $\bm{J}_{uC}$, $\bm{J}_{pC}$, $\bm{J}_{\phi C}$, $\bm{J}_{Cu}$, $\bm{J}_{Cp}$, and $\bm{J}_{C\phi}$, are not assembled. The first three are of order $\Delta t$, since the concentration acts on the other fields only through the dissolution porosity, which accumulates over the increment. Assembling the last three would add considerable cost with little expected gain in convergence. As the residuals retain all couplings, omitting these blocks would affect only the convergence rate, not the converged solution. Moreover, the gradient $\nabla\sigma_H$ in the drift term of \eqref{eq:flux} and the SUPG parameter $\tau_C$ are held fixed when forming the Jacobian, since their derivatives would considerably complicate it.

\subsection{Coupled Solution Schemes}
\label{sec:strategies}
The four residuals in Eqns.~\originaleqref{eq:residual_blocks} are coupled in ways that make their simultaneous solution difficult. The displacement and phase-field form a non-convex problem, whose Jacobian becomes indefinite once the material softens. The displacement and pressure form a saddle-point problem through the Biot coupling. The transport equation, in turn, depends on all other fields through the Darcy flux, the porosity, and the hydrostatic stress. A solution scheme must therefore balance robustness, the cost of each iteration, and the accuracy with which the coupling is resolved within an increment. This study evaluates seven schemes. All schemes share the discretization, the constitutive model, and the time integration. They range from fully staggered schemes, in which each field is solved on its own, through partially staggered schemes, in which two fields are solved together, to monolithic schemes, in which all four fields are solved at once. They differ in which fields are solved together, in the order of the solves, and in the Jacobian blocks retained in each solve.

\subsubsection{Fully Staggered Schemes}
\label{sec:fully_staggered}
In the fully staggered schemes (Cases~1--3), every field is solved on its own with the Newton method, using only its diagonal Jacobian block. As a result, each sub-problem is smaller and better conditioned than the coupled system. The displacement block, for instance, is symmetric positive definite. The price is that the coupling between the fields is resolved only through the exchange of values between the solves.

\noindent\textbf{Case~1: Single-pass staggered.} Each field is solved once per increment, without a loop over the fields. The coupling inputs of every residual, including the history variable, are taken from the last converged increment, not from the fields already solved in the current increment. The four residuals are therefore independent sub-problems, and the coupling is treated explicitly in time. Each increment requires only one solve per field. The coupled equations are therefore satisfied only approximately, with a splitting error that makes the accuracy sensitive to the time step.

\noindent\textbf{Case~2: Multi-pass staggered.} The field solves are repeated in sequence, each repetition being one pass, until the residuals of all fields, evaluated with the latest values, fall below their tolerances. The converged solution therefore satisfies the fully coupled equations, as in the monolithic schemes. The pressure is solved first, with the fixed-stress split of Kim et al.~\cite{kim2011stability}. In this split, the volumetric stress is held fixed during the pressure solve, and the storage of the pressure equation is augmented by the term
\begin{equation}
\frac{\alpha^2}{K_{\mathrm{dr}}}\, \frac{p^{n+1}_{(i)} - p^{n+1}_{(i-1)}}{\Delta t}
\label{eq:fixed_stress}
\end{equation}
where $K_{\mathrm{dr}}$ is the drained bulk modulus of the intact rock. The term vanishes at convergence and therefore affects only the convergence, not the solution. Since the number of passes can be large when the coupling is strong, the passes use Anderson acceleration~\cite{storvik2021accelerated}. Whenever the residual increases, Anderson acceleration is replaced by successive over-relaxation~\cite{farrell2017linear}, as in Jin and Svolos~\cite{jin2027monolithic}. The implementation details are given in~\ref{app:acceleration}.

\noindent\textbf{Case~3: Mixed staggered.} The fields are solved in the order $u \to \phi \to p \to C$, and the passes are repeated and accelerated as in Case~2. Similar to Navidtehrani et al.~\cite{navidtehrani2025phase}, the history variable is frozen at its value from the last converged increment, $\mathcal{H}^{n}$, which removes the non-convex displacement--phase-field coupling from the passes while the hydraulic coupling is still iterated. The pressure and transport equations therefore see the current displacement and phase-field, and the displacement sees the pressure of the previous pass, whereas the crack driving force responds to the strain and pressure of the previous increment, as in Case~1. Even when the passes converge, the coupled equations are therefore satisfied only approximately, and the accuracy remains sensitive to the time step during crack propagation. 

\subsubsection{Partially Staggered Schemes}
\label{sec:partially_staggered}
The partially staggered schemes solve two fields together and the remaining fields separately. As in Case~2, the sequence is repeated and accelerated until the residuals of all fields converge, so the converged solution satisfies the fully coupled equations. The schemes aim to resolve the strongest coupling within each pass while keeping the sub-problems smaller than the monolithic system. Two pairs are of interest. Solving $u$ and $p$ together resolves the Biot coupling, the strongest hydro-mechanical interaction. Solving $u$ and $\phi$ together resolves the non-convex fracture coupling, as in the monolithic treatment of dry phase-field fracture. The other pairs gain little, since the concentration acts on the other fields only through the slowly accumulating dissolution porosity, and the pressure and phase-field interact mainly through the displacement.

\noindent\textbf{Case~4: Partially staggered $\bm{[u, p]}$}. The displacement and pressure are solved together with the Newton method, followed by the phase-field and the concentration, $[u, p] \to \phi \to C$. The hydro-mechanical coupling blocks $\bm{J}_{up}$ and $\bm{J}_{pu}$ are retained. The Biot coupling is therefore resolved within each pass, and the sub-problem is a non-symmetric saddle-point problem. The phase-field is solved with the current displacement and pressure, and enters the $[u, p]$ solve with the value of the previous pass.

\noindent\textbf{Case~5: Partially staggered $\bm{[u, \phi]}$.} The displacement and phase-field are solved together, followed by the pressure and the concentration, $[u, \phi] \to p \to C$. Quasi-Newton methods have proven robust and efficient for the monolithic displacement--phase-field problem of dry fracture~\cite{wu2020bfgs,kristensen2020phase,ramos2025phase}. Following these works, the $[u, \phi]$ sub-problem is solved with the L-BFGS method of Section~\ref{sec:monolithic}, with the block-diagonal $\bm{B}_0$ of the two fields, so their coupling enters through the stored update pairs, as in Case~6. Crack growth and the stress redistribution it causes are thus resolved together within each pass. The sub-problem is non-convex, and its Jacobian becomes indefinite after the onset of softening. The pressure is solved with the current displacement and phase-field, and enters the $[u, \phi]$ solve with the value of the previous pass.

\subsubsection{Monolithic Schemes}
\label{sec:monolithic}
In the monolithic schemes (Cases~6 and~7), all fields are solved together, and every residual uses the current iterate of all fields. Each iteration therefore accounts for the full coupling, and the converged solution satisfies the fully coupled equations. The two schemes differ in how they compute the search direction.

\noindent\textbf{Case~6: L-BFGS monolithic.} The inverse Jacobian is replaced by a quasi-Newton approximation that is updated from the change of the residual between iterations~\cite{liu1989limited}. At iteration $k$, the search direction is
\begin{equation}
\Delta\bm{x}^{(k)} = -\bm{H}^{(k)} \bm{R}^{(k)}, \qquad \bm{x}^{(k+1)} = \bm{x}^{(k)} + \beta^{(k)} \Delta\bm{x}^{(k)}
\label{eq:lbfgs_step}
\end{equation}
where $\bm{H}^{(k)}$ approximates the inverse Jacobian and $\beta^{(k)}$ is the step length from the line search. After each step, the pair $\bm{s}^{(k)} = \bm{x}^{(k+1)} - \bm{x}^{(k)}$ and $\bm{y}^{(k)} = \bm{R}^{(k+1)} - \bm{R}^{(k)}$ is used to update the approximation with the BFGS formula
\begin{equation}
\bm{H}^{(k+1)} = \big( \bm{I} - \rho^{(k)} \bm{s}^{(k)} \bm{y}^{(k)\mathrm{T}} \big)\, \bm{H}^{(k)} \big( \bm{I} - \rho^{(k)} \bm{y}^{(k)} \bm{s}^{(k)\mathrm{T}} \big) + \rho^{(k)} \bm{s}^{(k)} \bm{s}^{(k)\mathrm{T}}, \qquad
\rho^{(k)} = \frac{1}{\bm{y}^{(k)\mathrm{T}} \bm{s}^{(k)}}
\label{eq:bfgs_update}
\end{equation}
which enforces the secant condition $\bm{H}^{(k+1)} \bm{y}^{(k)} = \bm{s}^{(k)}$. Since $\bm{y}^{(k)}$ is the change in the full coupled residual, it contains the response of each equation to changes in all fields. The updated approximation therefore acquires the coupling along the search directions. In the limited-memory variant, $\bm{H}^{(k)}$ is never formed. Only the last $m$ pairs are stored, and the product $\bm{H}^{(k)} \bm{R}^{(k)}$ is evaluated by the two-loop recursion of Nocedal and Wright~\cite{nocedal2006numerical}. The first loop runs backward over the stored pairs and removes their contributions from $\bm{R}^{(k)}$. The result is multiplied by an initial approximation $\bm{H}_0 = \bm{B}_0^{-1}$, and the second loop runs forward over the pairs and adds the corrections back. The memory and cost per iteration thus grow only linearly with the number of unknowns, and each iteration requires a single linear solve with $\bm{B}_0$. Here, $\bm{B}_0$ is the block-diagonal part of the Jacobian of Section~\ref{sec:residuals}, reassembled at every iteration. Each iteration therefore requires only independent solves with the diagonal blocks, while the coupling between the fields enters through the stored pairs, as in Jin and Svolos~\cite{jin2027monolithic}. A pair is stored only if it satisfies the curvature condition $\bm{y}^{(k)\mathrm{T}} \bm{s}^{(k)} > 0$ by a small margin. This keeps $\bm{H}^{(k)}$ positive definite where the coupled problem is not convex.

\noindent\textbf{Case~7: Newton monolithic.} The coupled system is solved with the Jacobian of Section~\ref{sec:residuals}, reassembled at every iteration. Since the off-diagonal blocks of the concentration are not assembled and $\nabla\sigma_H$ and $\tau_C$ are held fixed, the Jacobian is incomplete, and the scheme is an inexact Newton method that does not converge quadratically. Moreover, once the material softens, the Jacobian becomes indefinite, and the Newton direction may not reduce the residual. The line search of Section~\ref{sec:line_search} is then needed to keep the iteration convergent.

Table~\ref{tab:solver_summary} summarizes the groups of each scheme and the values of the other fields used by each residual.

\begin{table}[h!]
  \centering
  \caption{Solution schemes and the values of the other fields used by each residual. Superscript $n$ denotes the last converged increment, and fields without a superscript are at the current increment $n+1$. The subscript $(i)$ denotes the pass number in the repeated schemes.}
  \label{tab:solver_summary}
  \normalsize
  \setlength{\tabcolsep}{3.5pt}
  \renewcommand{\arraystretch}{1.6}
  \begin{tabular}{@{}cccccc@{}}
    \toprule
    Case \# & Groups & $\bm{R}_u$ & $\bm{R}_p$ & $\bm{R}_\phi$ & $\bm{R}_C$ \\
    \midrule
    1  & \makecell[c]{$[u]\,[\phi]\,[p]\,[C]$\\once} & $p^{n}, \phi^{n}, C^{n}$ & $u^{n}, \phi^{n}, C^{n}$ & $\mathcal{H}^{n}, u^{n}, p^{n}, C^{n}$ & $u^{n}, p^{n}, \phi^{n}$ \\
    2  & \makecell[c]{$[p]\,[u]\,[\phi]\,[C]$\\repeated} & $p_{(i)}, \phi_{(i-1)}, C_{(i-1)}$ & $u_{(i-1)}, \phi_{(i-1)}, C_{(i-1)}$ & $u_{(i)}, p_{(i)}, C_{(i-1)}$ & $u_{(i)}, p_{(i)}, \phi_{(i)}$ \\
    3  & \makecell[c]{$[u]\,[\phi]\,[p]\,[C]$\\repeated} & $p_{(i-1)}, \phi_{(i-1)}, C_{(i-1)}$ & $u_{(i)}, \phi_{(i)}, C_{(i-1)}$ & $\mathcal{H}^{n}, u^{n}, p^{n}, C^{n}$ & $u_{(i)}, p_{(i)}, \phi_{(i)}$ \\
    4  & \makecell[c]{$[u, p]\,[\phi]\,[C]$\\repeated} & $p_{(i)}, \phi_{(i-1)}, C_{(i-1)}$ & $u_{(i)}, \phi_{(i-1)}, C_{(i-1)}$ & $u_{(i)}, p_{(i)}, C_{(i-1)}$ & $u_{(i)}, p_{(i)}, \phi_{(i)}$ \\
    5 & \makecell[c]{$[u, \phi]\,[p]\,[C]$\\repeated} & $p_{(i-1)}, \phi_{(i)}, C_{(i-1)}$ & $u_{(i)}, \phi_{(i)}, C_{(i-1)}$ & $u_{(i)}, p_{(i-1)}, C_{(i-1)}$ & $u_{(i)}, p_{(i)}, \phi_{(i)}$ \\
    6 & $[u, p, \phi, C]$ & $p, \phi, C$ & $u, \phi, C$ & $u, p, C$ & $u, p, \phi$ \\
    7 & $[u, p, \phi, C]$ & $p, \phi, C$ & $u, \phi, C$ & $u, p, C$ & $u, p, \phi$ \\
    \bottomrule
  \end{tabular}
\end{table}

\subsection{Line Search and Time-Step Control}
\label{sec:line_search}
The Newton and L-BFGS directions in Section~\ref{sec:strategies} are not guaranteed to reduce the residual far from the solution, particularly after the onset of softening, when the Jacobian becomes indefinite. Each update is therefore scaled by a step length obtained from a gradient-based line search~\cite{ramos2025phase},
\begin{equation}
\bm{x}^{(k+1)} = \bm{x}^{(k)} + \beta^{(k)} \Delta\bm{x}^{(k)}
\label{eq:line_search}
\end{equation}
where $\Delta\bm{x}^{(k)}$ is the search direction and $\beta^{(k)}$ the step length. The step length is chosen as the root of the directional derivative $\bm{R}(\bm{x}^{(k)} + \beta\, \Delta\bm{x}^{(k)}) \cdot \Delta\bm{x}^{(k)}$, which requires no second derivatives. In the Cases~4 and~7, this root is located by bisection~\cite{heinzmann2026iterative}, as detailed in~\ref{app:line_search}. In Cases~3, 5, and~6, it is located by secant iterations~\cite{ramos2025phase}. In Cases~1 and~2, the displacement update is instead halved until the residual decreases. The iterations are repeated until the residual norm of each field falls below a prescribed tolerance.

The tension and shear tests use a fixed time step, identical for all solution schemes. The hydraulic fracture problem uses an adaptive time step. An increment that fails to converge, because a group exceeds its maximum number of iterations or the passes do not converge, is discarded. The solution and all internal variables are then reset to the last converged increment, and the increment is repeated with a reduced time step. The time step is increased again after a number of consecutive converged increments.

\subsection{Reduced Models}
\label{sec:reduced_models}
To isolate the effect of each process, three special cases of the model are also solved. These are the purely mechanical (M), hydro-mechanical (HM), and chemo-mechanical (CM) models. They use the same implementation as the full chemo-hydro-mechanical (CHM) model, and each process is switched off without changing the formulation. The flow and the chemistry are switched off in different ways, as described below.

In the CM model, the flow is switched off by fixing the field that carries it. Zero pore pressure ($p=0$) is prescribed in the whole domain and kept fixed during the analysis. The pressure is thus treated as known, and the fluid mass balance, \eqref{eq:poro_pdes_b}, is not solved. In the assembled system, \eqref{eq:global_newton_system}, the pressure degrees of freedom are excluded from the unknowns, so that $\bm{R}_p$ and the pressure row and column of the Jacobian, \eqref{eq:global_jacobian}, do not enter the solution, and the coupled system is solved for $\bm{x} = \{\mathbf{u}, C, \phi\}$ only. No other change is made to the implementation. 

In the HM model, the chemistry is instead switched off by suppressing the reaction through which it acts on the rock,
\begin{equation}
\dot{\Phi}_T \equiv 0
\label{eq:no_chem}
\end{equation}
The matrix porosity \eqref{eq:matrix_porosity} therefore remains at its initial value, $\Phi_m = \Phi_0$, and the chemical damage, \eqref{eq:chem_damage}, remains zero, so the CO$_2$ affects neither the storage, the stiffness, nor the crack driving force. The concentration is still solved with \eqref{eq:transport}, which remains well posed, since $\Phi_f = \Phi_0 + \zeta > 0$ in \eqref{eq:transport_porosity}. Moreover, the prescribed and the initial concentrations are zero, so no CO$_2$ enters the domain, and $C = 0$ everywhere.

In the M model, the pore pressure is fixed at zero as in the CM model, and the chemistry is switched off as in the HM model. Table~\ref{tab:reduced_models} summarizes the four models.

\begin{table}[h!]
  \centering
  \caption{Reduced models and their settings.}
  \label{tab:reduced_models}
  \small
  \renewcommand{\arraystretch}{1.3}
  \begin{tabular}{@{}lcccc@{}}
    \toprule
    Model & Unknowns & Pore pressure & Dissolution & $C_0$ on $\partial\Omega_C$ \\
    \midrule
    M   & $\mathbf{u}, \phi, C$    & fixed, $p = 0$ & $\dot{\Phi}_T \equiv 0$  & 0 \\
    HM  & $\mathbf{u}, p, \phi, C$ & solved         & $\dot{\Phi}_T \equiv 0$  & 0 \\
    CM  & $\mathbf{u}, \phi, C$    & fixed, $p = 0$ & \eqref{eq:porosity_rate} & prescribed \\
    CHM & $\mathbf{u}, p, \phi, C$ & solved         & \eqref{eq:porosity_rate} & prescribed \\
    \bottomrule
  \end{tabular}
\end{table}

\subsection{Evaluation Framework}
\label{sec:evaluation}
All seven schemes are run with the same code. This ensures they share the residuals, Jacobian blocks, and discretization of each problem. They also use the same residual tolerances, cutback rule, and nominal time step (\ref{app:solver_settings}). Differences in the results therefore stem from the solution schemes alone. The simulations are run one at a time on the same workstation, with an Intel Xeon w3-2435 processor and 12 MPI processes, and with a wall-clock limit of $24$~h. A simulation that does not reach its endpoint, either because an increment does not converge or because it reaches the wall-clock limit, is counted as incomplete. It is reported up to its last converged increment and included in the robustness assessment, with its cost measured up to termination. The schemes are evaluated in terms of accuracy, computational cost, and robustness.
\subsubsection{Accuracy}
The accuracy of each scheme is assessed through the quantities that characterize each problem. These include the load--displacement curves for tension and shear, the pressure history at the injection point, the crack path, and the concentration front for the dissolution-assisted hydraulic fracture. The error for each scheme is the relative difference between one characteristic quantity and its reference value. These quantities are the displacement at failure for tension, the peak force for shear, and the pressure in the source region at the end of the simulation for the dissolution-assisted hydraulic fracture. Case~2 is taken as the reference, since the multi-pass staggered scheme, also known as alternate minimization, is proven to converge to a critical point of the energy in brittle fracture~\cite{bourdin2007numerical,burke2010adaptive,heinzmann2026iterative}, whereas stopping the passes early yields an inaccurate crack phase field~\cite{ambati2015review}. For Case~1 and Case~3, which lag the crack growth by one increment, this error decreases with the time step size~\cite{alaleeli2026}. For fairness, the same time step is used for all schemes, so they are evaluated under identical conditions.
\subsubsection{Computational Cost}
The computational cost of each scheme is measured by its speed, measured by total wall-clock time and wall-clock time per accepted increment. The total time gives the cost of the whole simulation, while the time per increment removes the effect of the number of increments, which differs between schemes when the time step is adaptive or a simulation does not complete. The cumulative wall-clock time is also shown over the increments, to locate where the cost arises.

To explain these costs, we report two iteration counts per increment, as defined in Table~\ref{tab:iteration_counts}. The outer count is the number of times all four fields are updated before the increment is accepted. The inner count is the number of Newton or L-BFGS iterations of the individual field or group solves, summed over all fields and passes of the increment. Only iterations that require a linear solve are counted.

\begin{table}[h!]
  \centering
  \caption{Iteration counts per increment for each solution scheme.}
  \label{tab:iteration_counts}
  \small
  \setlength{\tabcolsep}{4pt}
  \renewcommand{\arraystretch}{1.3}
  \begin{tabular}{@{}ccl@{}}
    \toprule
    Case \# & Outer iterations & Inner iterations \\
    \midrule
    Case 1 & Always 1 & Newton iterations of the $u$, $\phi$, $p$, and $C$ solves \\
    Case 2 & Number of passes & Newton iterations of the $p$, $u$, $\phi$, and $C$ solves, summed over passes \\
    Case 3 & Number of passes & Newton iterations of the $u$, $\phi$, $p$, and $C$ solves, summed over passes \\
    Case 4 & Number of passes & Newton iterations of the $[u, p]$, $\phi$, and $C$ solves, summed over passes \\
   Case 5 & Number of passes & L-BFGS iterations of the $[u, \phi]$ solve and Newton iterations \\
      &                  & of the $p$ and $C$ solves, summed over passes \\
    Case 6 & L-BFGS iterations & Same as outer \\
    Case 7 & Newton iterations & Same as outer \\
    \bottomrule
  \end{tabular}
\end{table}

\subsubsection{Robustness}
The robustness is quantified by whether each simulation completes and by the iteration-burst factors, which are
\begin{equation}
B_{95}^{(s)} = \frac{n_{95}^{(s)}}{\bar{n}^{(s)}}, \qquad
B_{99}^{(s)} = \frac{n_{99}^{(s)}}{\bar{n}^{(s)}}, \qquad
B_{\max}^{(s)} = \frac{n_{\max}^{(s)}}{\bar{n}^{(s)}}
\label{eq:burst}
\end{equation}
where $\bar{n}^{(s)}$ is the mean number of inner iterations per accepted increment, and $n_{95}^{(s)}$, $n_{99}^{(s)}$, and $n_{\max}^{(s)}$ are its 95th percentile, its 99th percentile, and its maximum. $B_{95}$ and $B_{99}$ indicate whether demanding increments are frequent, i.e., occur in more than 5\% and 1\% of the increments. $B_{\max}$ measures the single most demanding increment. Since a few very demanding increments raise the mean, $B_{95}$ and $B_{99}$ can fall below one, and the three factors are therefore read together. For simulations that do not complete, the burst factors include the last, non-converged increment, counted with the maximum number of iterations. They are therefore not comparable with those of the completed simulations. These measures, together with the error and the wall-clock times, are summarized for each solved problem in a robustness matrix.
\FloatBarrier
%---------------------------------------------------------------%
\section{Numerical Examples}
\label{sec:examples}
%---------------------------------------------------------------%
This section first verifies the model in Section~\ref{sec:model} against analytical and reference solutions, then evaluates the seven solution schemes in Section~\ref{sec:strategies} on three problems of increasing complexity: simple tension, simple shear, and dissolution-assisted hydraulic fracture. The metrics of Section~\ref{sec:evaluation} are used throughout.

\subsection{Verification}
\label{sec:verification}
The model is verified with two benchmark problems that test flow along a fracture and the opening of a pressurized crack. Both are solved with Case~6 and Case~2.

\subsubsection{Pressure Distribution in a Single Crack}
\label{sec:ver_single_crack}

\begin{figure}[!t]
  \centering
  \begin{subfigure}[b]{0.4\linewidth}
    \centering
    \includegraphics[height=10cm]{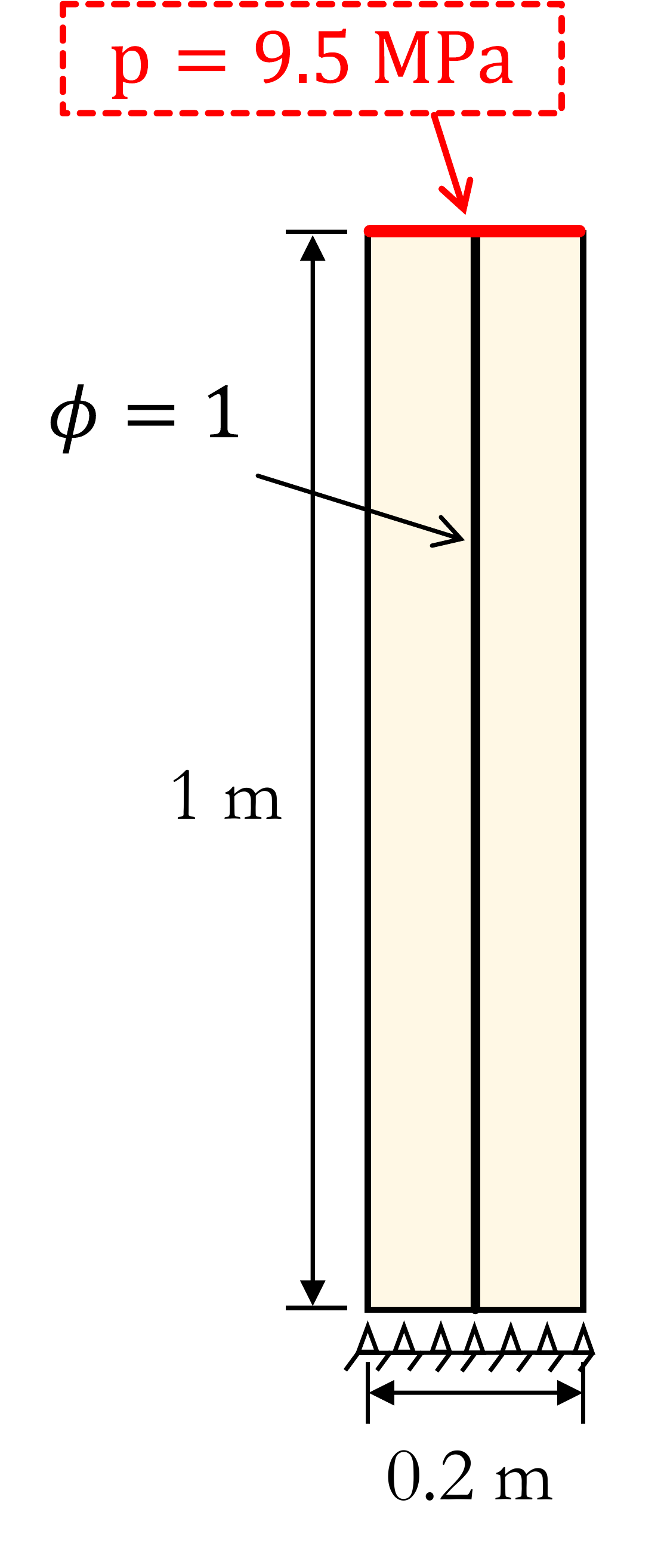}
    \caption{}
  \end{subfigure}\hspace{0.04\linewidth}
  \begin{subfigure}[b]{0.5\linewidth}
    \centering
    \includegraphics[height=10cm]{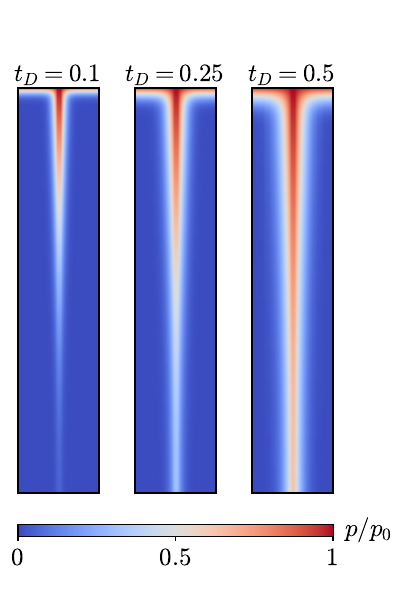}
    \caption{}
  \end{subfigure}\\[4pt]
  \begin{subfigure}{\linewidth}
    \centering
    \includegraphics{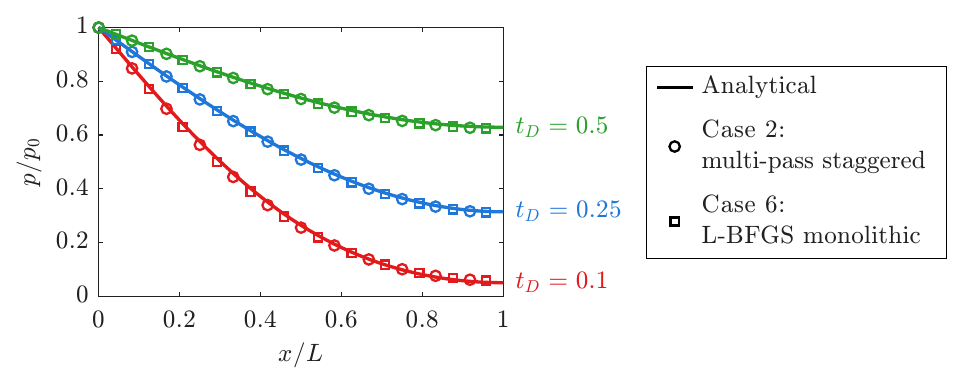}
    \caption{}
  \end{subfigure}
  \caption{Pressure distribution in a single crack: (a) geometry and boundary conditions, (b) $p/p_0$ contours, and (c) $p/p_0$ along the crack at $t_D = 0.1$, $0.25$, and $0.5$, compared with the analytical solution.}
  \label{fig:ver_single_crack}
\end{figure}

The fluid flow along a fracture is verified with the single-crack problem. Fig.~\ref{fig:ver_single_crack}a shows the setup. A crack of length $L = 1$~m and constant aperture $\omega$ is represented by the phase field, which is held fixed, in a matrix of very low permeability and porosity, $\kappa_0 = 10^{-20}$~m$^2$ and $\Phi_0 = 2 \times 10^{-5}$. The pressure $p_0 = 9.5$~MPa is prescribed at the crack mouth, and the fluid has the viscosity $\mu_f = 10^{-3}$~Pa\,s and compressibility $1/K_f = 4.55 \times 10^{-10}$~Pa$^{-1}$. The permeability of the crack follows the cubic law~\eqref{eq:cubic_law} with the prescribed aperture. The pressure along the crack then follows a one-dimensional diffusion problem, whose analytical solution is given by Yang et al.~\cite{yang2018hydraulic} in terms of the dimensionless time
\begin{equation}
t_D = \frac{\omega^2 K_f}{12\, \mu_f L^2}\, t
\label{eq:tD}
\end{equation}
The aperture $\omega$ is chosen such that $t_D/t = 1$~s$^{-1}$. We use the AT1 crack density with $\ell = 10$~mm, and the fixed time step is $\Delta t = 0.01$~s.

Fig.~\ref{fig:ver_single_crack}c shows the normalized pressure along the crack at $t_D = 0.1$, $0.25$, and $0.5$. The pressure front advances from the mouth into the crack, and both schemes closely follow the analytical solution. The relative $L^2$ error decreases from $1.8\%$ at $t_D = 0.1$ to $0.47\%$ at $t_D = 0.5$, and the two schemes differ by less than $0.04\%$. The regularized crack with the cubic law therefore reproduces the flow in a sharp fracture.

\subsubsection{Sneddon's Internally Pressurized Line Crack}
\label{sec:ver_sneddon}

\begin{figure}[!t]
  \centering
  \begin{subfigure}{\linewidth}
    \centering
    \includegraphics[width=0.6\linewidth]{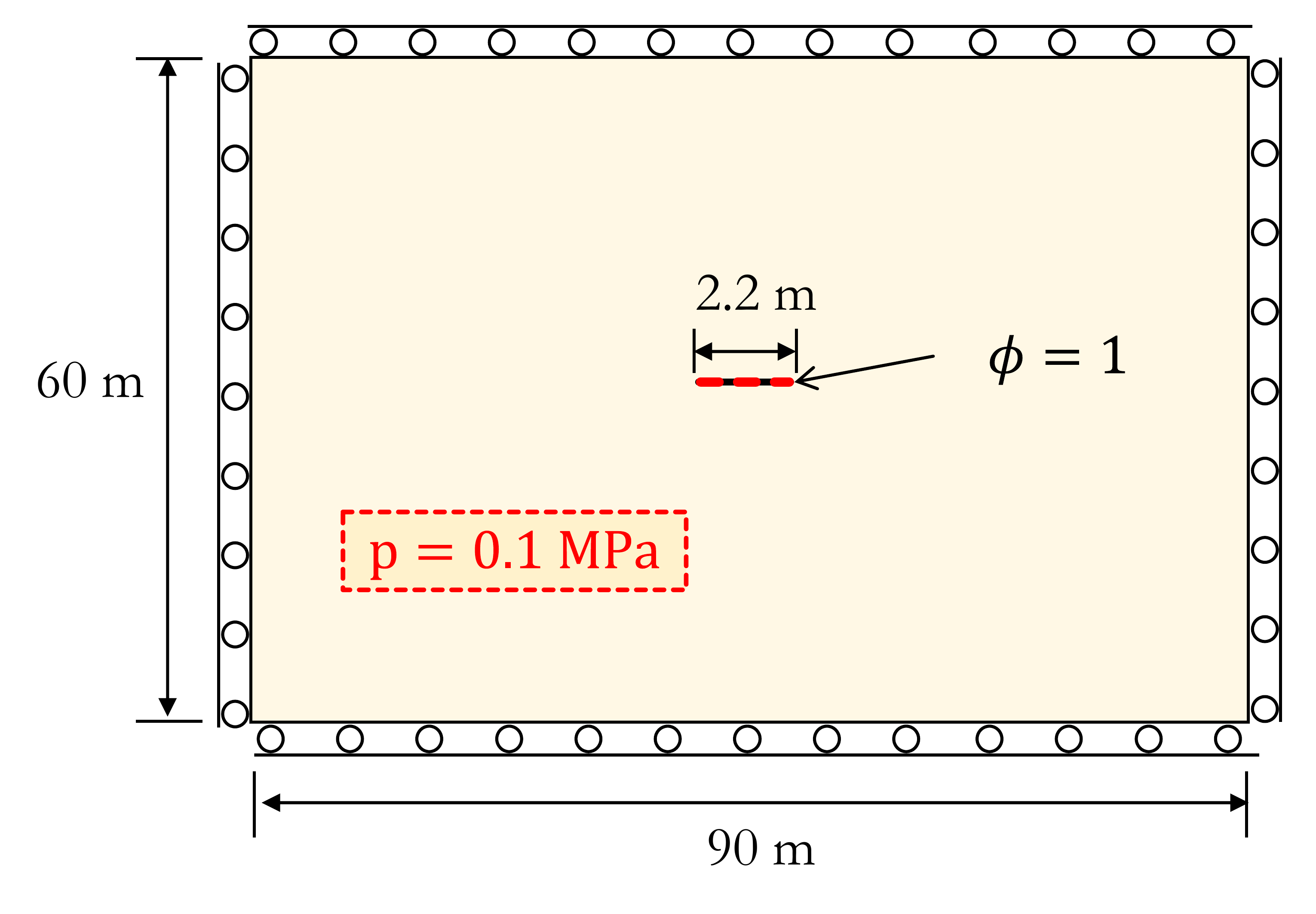}
    \caption{}
  \end{subfigure}
  \includegraphics[width=\linewidth]{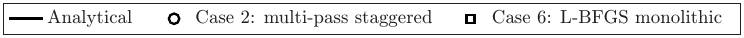}\\[2pt]
  \begin{subfigure}{0.5\linewidth}
    \centering
    \includegraphics[width=\linewidth]{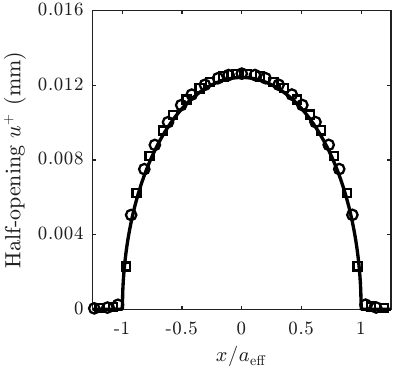}
    \caption{}
  \end{subfigure}%
  \begin{subfigure}{0.5\linewidth}
    \centering
    \includegraphics[width=\linewidth]{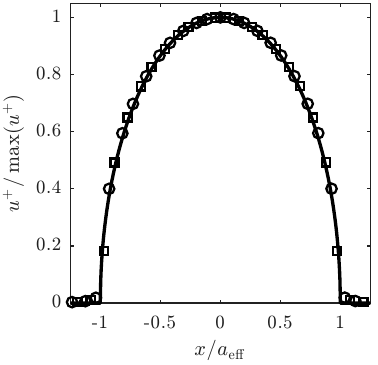}
    \caption{}
  \end{subfigure}
  \caption{Sneddon's pressurized crack: (a) geometry and boundary conditions, (b) half-opening, and (c) normalized half-opening along the crack, compared with the analytical solution.}
  \label{fig:ver_sneddon}
\end{figure}

The coupling between pressure and crack opening is verified using Sneddon's problem of a line crack loaded by internal pressure~\cite{sneddon1969crack}. Fig.~\ref{fig:ver_sneddon}a shows the setup. A crack of half-length $a_0 = 1.1$~m is represented by a fixed phase field with the AT1 crack density and $\ell = 50$~mm, on a mesh with element size $h = 25$~mm. The elastic medium has $E = 17$~GPa and $\nu = 0.2$, and the pressure $p = 0.1$~MPa is applied in the crack. The Biot coefficient of the intact material is set to zero; therefore, the pressure acts only on the crack faces through the degraded Biot coefficient~\eqref{eq:biot}. For a regularized crack, the opening extends over an effective half-length $a_{\text{eff}}$, slightly larger than $a_0$, given by You and Yoshioka~\cite{you2023poroelastic}, and the analytical half-opening reads
\begin{equation}
u^+(x) = \frac{2\, p\, a_0}{E'} \sqrt{1 - \left( \frac{x}{a_{\text{eff}}} \right)^2}, \qquad E' = \frac{E}{1 - \nu^2}
\label{eq:sneddon}
\end{equation}

Figs.~\ref{fig:ver_sneddon}b and c compare the computed half-opening and its normalized shape with \eqref{eq:sneddon}. The openings computed with Cases~2 and~6 are identical and follow the elliptical profile, with a relative $L^2$ error of $3.1\%$ in the opening and $2.0\%$ in the normalized shape. The maximum opening differs from the analytical value $2pa_0/E'$ by $1.7\%$. The remaining difference is concentrated near the crack tips, where the regularized crack smooths the square-root singularity of the sharp crack.

Together, the two tests verify the fracture flow and the pressure--opening coupling on which the analyses below rely.

\subsection{Simple Tension}
\label{sec:tension}

\begin{figure}[!t]
  \centering
  \includegraphics[width=0.99\linewidth]{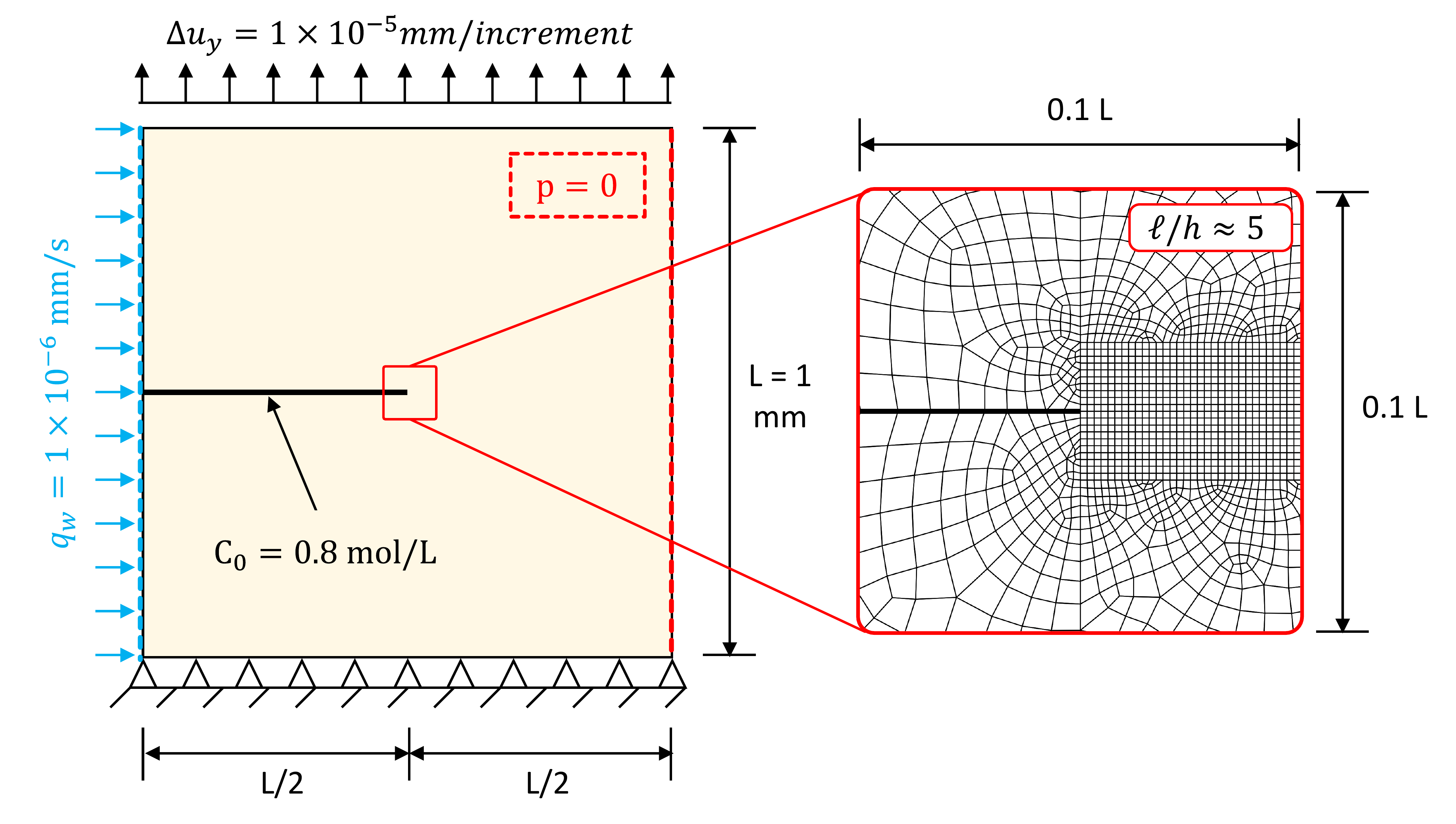}
  \caption{Simple tension: geometry, boundary conditions, and mesh.}
  \label{fig:tension_setup}
\end{figure}

The first problem is the single-edge-notched specimen under tension of Miehe et al.~\cite{miehe2010phase}. Schuler et al.~\cite{schuler2020chemo} applied the chemo-mechanical phase-field model to this geometry for a calcite-cemented sandstone exposed to CO$_2$, and Alaleeli et al.~\cite{alaleeli2026} compared solution schemes for that same model. The elastic, fracture, and chemical constants follow these studies. The test is extended here to the full chemo-hydro-mechanical setting by adding a Darcy flow through the specimen. Fig.~\ref{fig:tension_setup} shows the setup. The specimen is a square of side $L = 1$~mm with a horizontal slit of length $L/2$ from the left edge at mid-height. The bottom edge is fixed, and the top edge is displaced vertically at a constant rate with a fixed time step. A constant fluid influx $q_w$ is prescribed on the left edge, and the pressure is set to zero on the right edge. The top and bottom edges and the slit faces are impermeable. The fluid therefore flows from left to right past the slit. The concentration $C_0 = 0.8$~mol/L is prescribed on the slit faces, through which the CO$_2$ enters the specimen. The mesh is refined along the expected crack path ahead of the slit and coarsened elsewhere, as shown in the zoomed view of Fig.~\ref{fig:tension_setup}. The material, loading, and mesh parameters of all three problems are listed in Table~\ref{tab:parameters}.

\begin{table}[h!]
  \caption{Material, transport, loading, and mesh parameters of the simple tension and shear tests and of the dissolution-assisted hydraulic fracture problem.}
  \label{tab:parameters}
  \small
  \renewcommand{\arraystretch}{1.15}
  \begin{tabular}{@{}llcc@{}}
    \toprule
    & Parameter & Tension / shear & Hydraulic fracture \\
    \midrule
    Skeleton & $E$ (GPa) & 20 & 20 \\
             & $\nu$ & 0.2 & 0.2 \\
             & $G_c$ (N/mm) & 0.35 & 0.05 \\
             & $\ell$ (mm) & 0.0075 & 10 \\
             & $\eta$ (MPa\,s) & 0 & 0.125 \\
    \midrule
    Fluid & $\alpha_m$ & 0.75 & 0.6 \\
          & $\Phi_0$ & 0.1 & 0.15 \\
          & $K_s$ (GPa) & 37 & 27.8 \\
          & $K_f$ (GPa) & 2.17 & 2.17 \\
          & $\kappa_0$ (mm$^2$) & $2 \times 10^{-14}$ & $3.95 \times 10^{-11}$ \\
          & $\mu_f$ (Pa\,s) & $10^{-3}$ & $0.89 \times 10^{-3}$ \\
          & $b_1$, $b_2$ & $5.8 \times 10^5$, 2 & $5.8 \times 10^5$, 2 \\
    \midrule
    Transport and & $D_0$ (mm$^2$/s) & $2 \times 10^{-6}$ & $2 \times 10^{-3}$ \\
    chemistry     & $D_p$ (mm$^2$/s) & $1.25 \times 10^{-7}$ & $1.25 \times 10^{-4}$ \\
                  & $T_0$ (K) & 363 & 298.15 \\
                  & $r$ & 10 & 10 \\
                  & $\Phi_{\text{cal},0}$ & 0.0739 & 0.1 \\
                  & $A_0$ (mm$^{-1}$) & $2.71 \times 10^{-3}$ & 2.71 \\
                  & $K_h$ & $1.73 \times 10^{-3}$ & $1.73 \times 10^{-3}$ \\
                  & $K_{a1}$ & $2.5 \times 10^{-4}$ & $2.5 \times 10^{-4}$ \\
    \midrule
    Loading & Time step & $\Delta t = 4000$~s & $\Delta t = 500$~s \\
            & Load step & $\Delta u = 10^{-5}$~mm & $\Delta Q = 2.5 \times 10^{-3}$~mm$^2$/s \\
            & Load limit & $1.2 \times 10^{-2}$ / $2.5 \times 10^{-2}$~mm & $Q = 0.5$~mm$^2$/s \\
            & Fluid influx & $q_w = 10^{-6}$~mm/s & $Q(t)$, \eqref{eq:clavijo_rate} \\
            & $C_0$ (mol/L) & 0.8 & 0.1 \\
    \midrule
    Mesh & Elements & 17,374 / 25,118 & 17,734 \\
         & $\ell/h$ & $\approx 5$ & $\approx 4$ \\
    \bottomrule
  \end{tabular}
\end{table}

\subsubsection{Effect of the Coupled Processes}
\label{sec:tension_physics}
To isolate the contribution of each process, we first solve the tension test with the reduced models in Section~\ref{sec:reduced_models}. The M model has neither flow nor chemistry, the HM model has no chemistry, and the CM model has no flow. The full model (CHM) is run at three influx velocities, $q_w = 10^{-5}$, $10^{-6}$, and $10^{-7}$~mm/s. All models use the same mesh, time step, and solver as Case~6.

\begin{figure}[!t]
  \centering
  \includegraphics[width=0.9\linewidth]{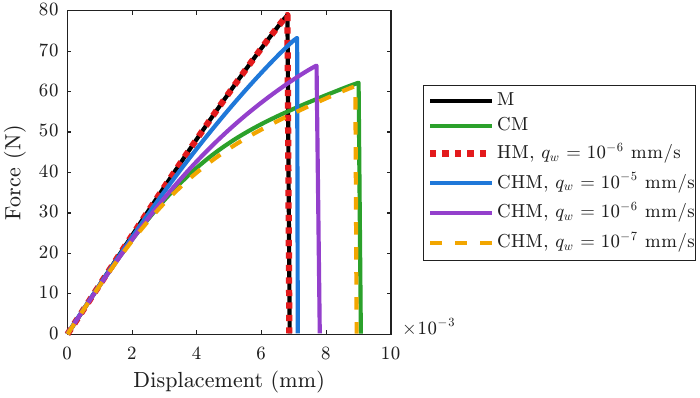}
  \caption{Simple tension: force--displacement curves of the M, CM, HM, and CHM models.}
  \label{fig:tension_physics_fd}
\end{figure}

Fig.~\ref{fig:tension_physics_fd} shows the force--displacement curves. The HM curve coincides with the M curve because the maximum pressure remains below $0.02$~MPa. In contrast, the CM model peak force drops by about $20\%$ because dissolution acts on a large portion of the domain. In the CHM model, the flow carries the CO$_2$ downstream. The chemically damaged zone therefore narrows as the influx velocity increases. The peak force of the CHM model increases with the influx velocity, from about the CM response at the lowest velocity to about $7\%$ below the M model at the highest.

\begin{figure}[!t]
  \centering
  \includegraphics[width=0.99\linewidth]{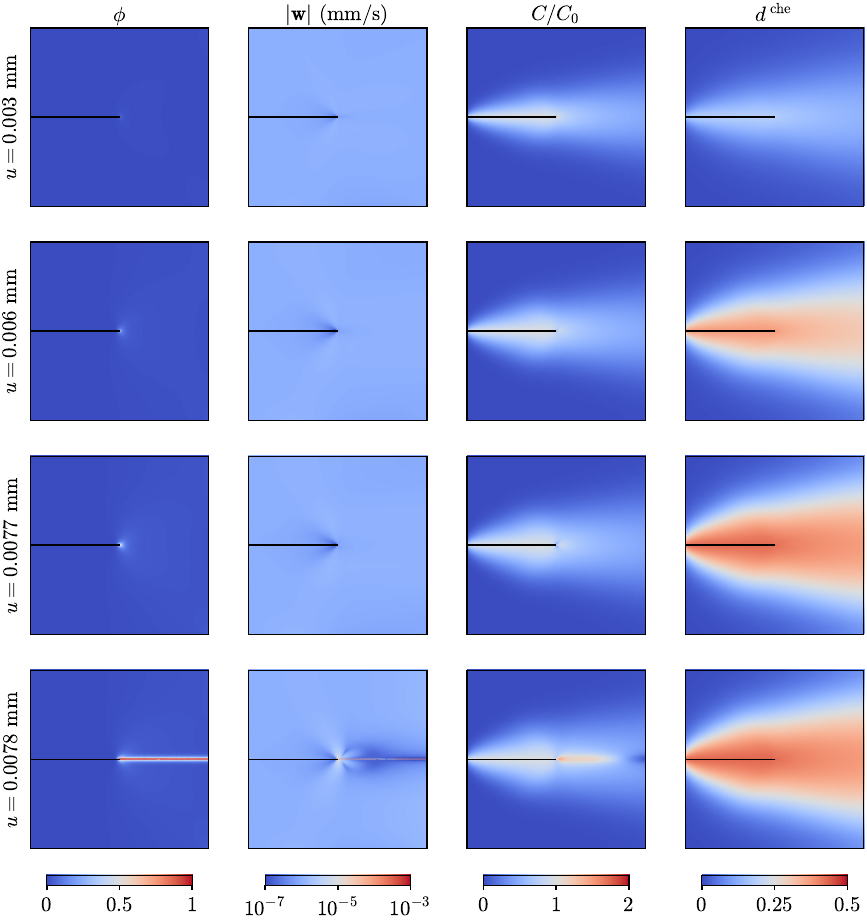}
  \caption{Simple tension, CHM model with $q_w = 10^{-6}$~mm/s: phase field, magnitude of the fluid velocity, normalized CO$_2$ concentration, and chemical damage at four displacements.}
  \label{fig:tension_fields}
\end{figure}

Fig.~\ref{fig:tension_fields} shows how the crack, fluid flow, normalized CO$_2$ concentration, and chemical damage evolve in the CHM model with $q_w = 10^{-6}$~mm/s. The last row shows the increment of unstable crack propagation, in which the crack extends through the remaining ligament to the right edge. The fluid enters through the left edge and flows toward the drained right edge, so the CO$_2$ supplied at the slit faces is advected ahead of the slit and forms a plume along the expected crack path. The chemical damage follows the plume and weakens the rock ahead of the slit tip long before the crack initiates. Once the crack has propagated to the right edge, its permeability \eqref{eq:cubic_law} greatly exceeds that of the matrix. The crack then becomes the preferential flow path, the fluid fills the newly created crack volume, and the Darcy flux localizes along the crack and advects the CO$_2$ toward the right edge. Along the crack, $C/C_0$ exceeds one, because the stress-assisted drift in \eqref{eq:flux} carries the CO$_2$ toward the high hydrostatic stress around the crack. The crack therefore concentrates the chemical damage ahead of its own path. Crack growth thus couples the displacement, phase field, and concentration fields, and the solution schemes must resolve this interaction.

Notably, chemical damage spreads over a wide zone rather than being confined to a narrow band around the crack path. As in Schuler et al.~\cite{schuler2020chemo} and Alaleeli et al.~\cite{alaleeli2026}, this follows from the chemistry itself. The chemical damage is a local function of dissolved calcite, which in turn depends only on local concentration, so the damage inherits the diffusive spreading of CO$_2$. This spreading is amplified because dissolution follows a kinetic rate law \eqref{eq:dissolution_rate}, so calcite dissolves wherever CO$_2$ is present rather than at a sharp reaction front; chemical damage cannot decrease, so it records the entire exposure history of the plume. In the present model, the fluid flow adds further mechanisms. The Darcy flux advects the CO$_2$ downstream of the slit, and the hydrodynamic dispersion \eqref{eq:dispersion} grows with the pore velocity and spreads the plume both along and across the flow direction. Once the crack forms, the flow localizes in the crack, whose enhanced permeability is distributed by the phase-field regularization over a band of width $\ell$, and the CO$_2$ is carried along this band.

\subsubsection{Solver Performance}
\label{sec:tension_solvers}
\begin{figure}[t]
\centering
\includegraphics[scale=0.87]{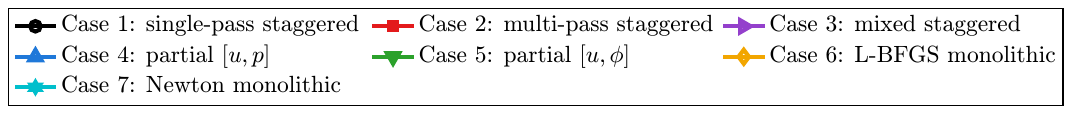}\\[2pt]
\begin{subfigure}[b]{0.49\linewidth}\centering\includegraphics[scale=0.87]{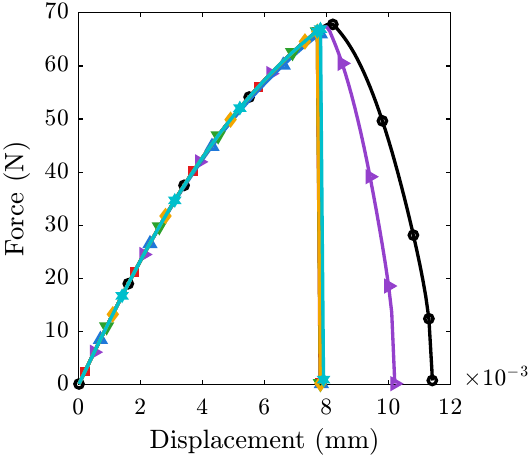}\caption{}\end{subfigure}\hfill
\begin{subfigure}[b]{0.49\linewidth}\centering\includegraphics[scale=0.87]{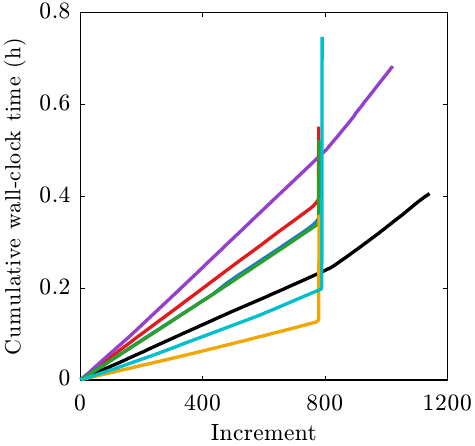}\caption{}\end{subfigure}
\caption{Simple tension: (a) force--displacement curves and (b) cumulative wall-clock time.}
\label{fig:tension_fd}
\end{figure}

\begin{figure}[!t]
  \centering
  \begin{subfigure}[c]{0.99\linewidth}
    \centering
    \includegraphics[width=\linewidth]{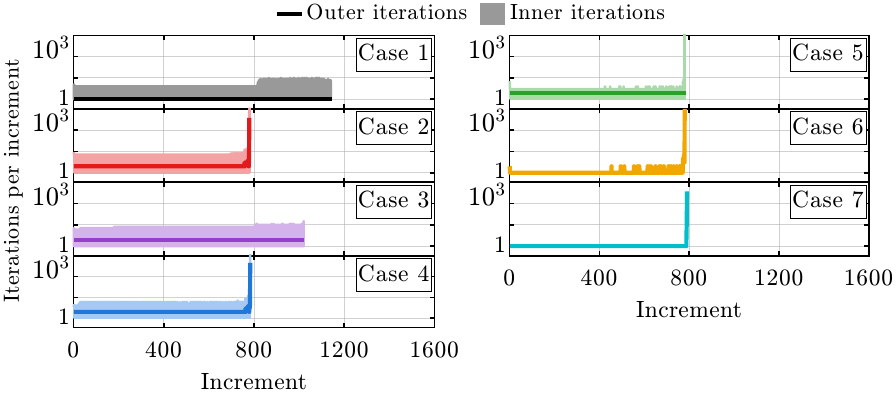}
    \caption{}
  \end{subfigure}\\[16pt]
  \begin{subfigure}{\linewidth}
    \centering
    \includegraphics[width=0.99\linewidth]{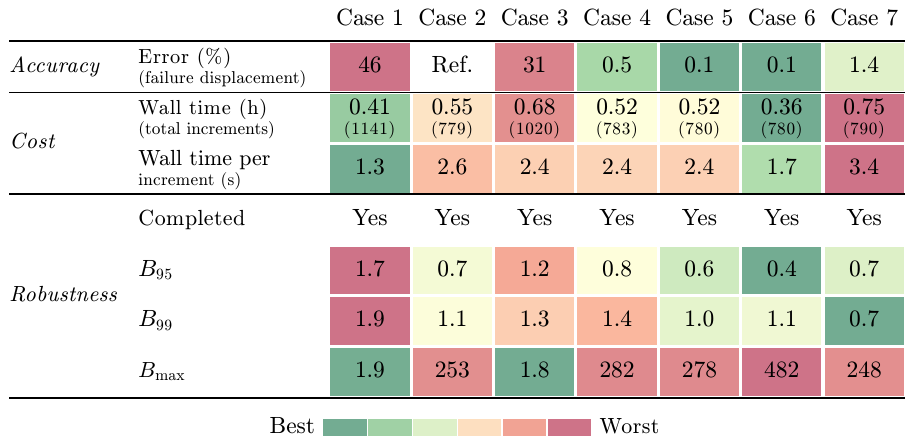}
    \caption{}
  \end{subfigure}
  \caption{Simple tension: (a) number of outer and inner iterations per increment and (b) robustness matrix.}
  \label{fig:tension_iters}
\end{figure}

Fig.~\ref{fig:tension_fd} shows the force--displacement curves of the seven schemes. Up to the peak load, all schemes give the same response. Cases~2 and~4--7 converge the coupled residual within each increment and predict a brittle failure, in which the crack propagates unstably through the remaining ligament within a single increment and the force drops to zero. These five cases agree within $1.5\%$ in the displacement at failure (Fig.~\ref{fig:tension_iters}b). Cases~1 and~3, in contrast, soften gradually, and their displacement at failure exceeds that of Case~2 by $46\%$ and $31\%$, respectively. In both, the phase field is driven by the history variable of the previous increment, so the crack growth lags behind the loading by one increment.

Fig.~\ref{fig:tension_iters} shows the cost. Case~6 is the fastest of the five accurate cases, at $0.36$~h total, followed by Cases~4 and~5 at $0.52$~h each and Case~2 at $0.55$~h. Case~7 is the slowest, with $0.75$~h, since it has the highest cost per increment, $3.4$~s against $1.7$--$2.6$~s for Cases~2 and~4--6. Case~1 has the lowest cost per increment, $1.3$~s. Before the peak load, all schemes need few iterations per increment (Fig.~\ref{fig:tension_iters}a), and the wall-clock time grows almost linearly (Fig.~\ref{fig:tension_fd}b). Cases~2 and~4--7 then spend a large part of their effort in the single increment of unstable crack propagation, which appears as a vertical jump in the wall-clock time.

All seven schemes complete the test. For Cases~2 and~4--7, the increment of unstable crack propagation needs up to a few thousand inner iterations, which gives $B_{\max}$ between about $250$ and $480$, while $B_{95}$ and $B_{99}$ remain close to one. The burst is therefore a single event rather than a frequent one. Cases~1 and~3 have no bursts, with $B_{\max} < 2$, because their crack grows over many increments.

In tension, the schemes therefore differ mainly in accuracy, not in robustness. Case~6 is the cheapest accurate scheme, and Cases~1 and~3 are cheap per increment but delay the failure and would require a much smaller time step to capture the same brittle failure.

\subsection{Simple Shear}
\label{sec:shear}

\begin{figure}[!t]
  \centering
  \includegraphics[width=0.99\linewidth]{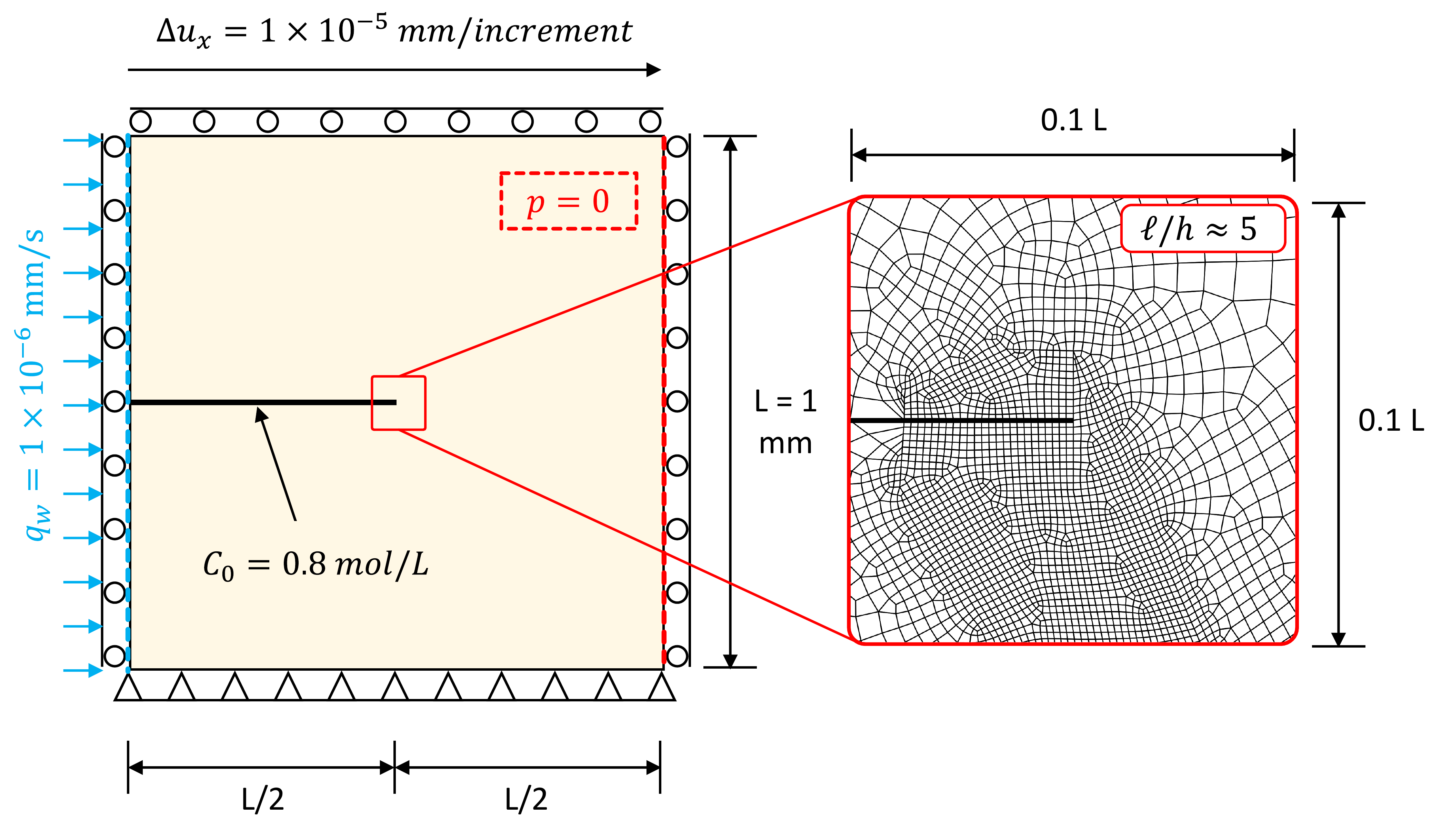}
  \caption{Simple shear: geometry, boundary conditions, and mesh.}
  \label{fig:shear_setup}
\end{figure}

The second problem is the single-edge-notched specimen under shear~\cite{miehe2010phase}, whose chemo-mechanical version was also used by Alaleeli et al.~\cite{alaleeli2026}, and it is extended here in the same way as the tension test. Here the crack curves away from the slit. Its path is therefore not known in advance, and the tensile and compressive parts of the energy interact. Fig.~\ref{fig:shear_setup} shows the setup. The geometry, the parameters (Table~\ref{tab:parameters}), and the hydraulic and chemical boundary conditions are those of the tension test. The bottom edge is fixed, and the top edge is displaced horizontally at a constant rate with a fixed time step, with its vertical displacement constrained. The vertical displacement of the left and right edges is also constrained. Since the crack path is curved, the mesh is refined in a curved band that follows the expected path from the slit tip to the bottom edge, as shown in the zoomed view of Fig.~\ref{fig:shear_setup}.

\subsubsection{Effect of the Coupled Processes}
\label{sec:shear_physics}
\begin{figure}[!t]
  \centering
  \includegraphics[width=0.9\linewidth]{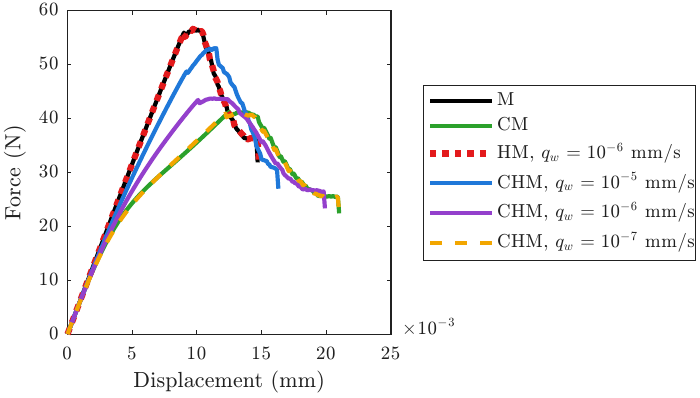}
  \caption{Simple shear: force--displacement curves of the M, CM, HM, and CHM models.}
  \label{fig:shear_physics_fd}
\end{figure}

The reduced models of Section~\ref{sec:tension_physics} are also analyzed in shear, again with Case~6. Fig.~\ref{fig:shear_physics_fd} shows the force--displacement curves. The trends are the same as in tension. The HM model follows the M model up to the peak. The chemistry lowers the peak force by about a quarter in the CM model, in which the CO$_2$ spreads by diffusion and stress-assisted drift only. A faster influx confines the CO$_2$ to the slit and the crack, and raises the peak force of the CHM model toward that of the M model.

\begin{figure}[!t]
  \centering
  \includegraphics[width=0.99\linewidth]{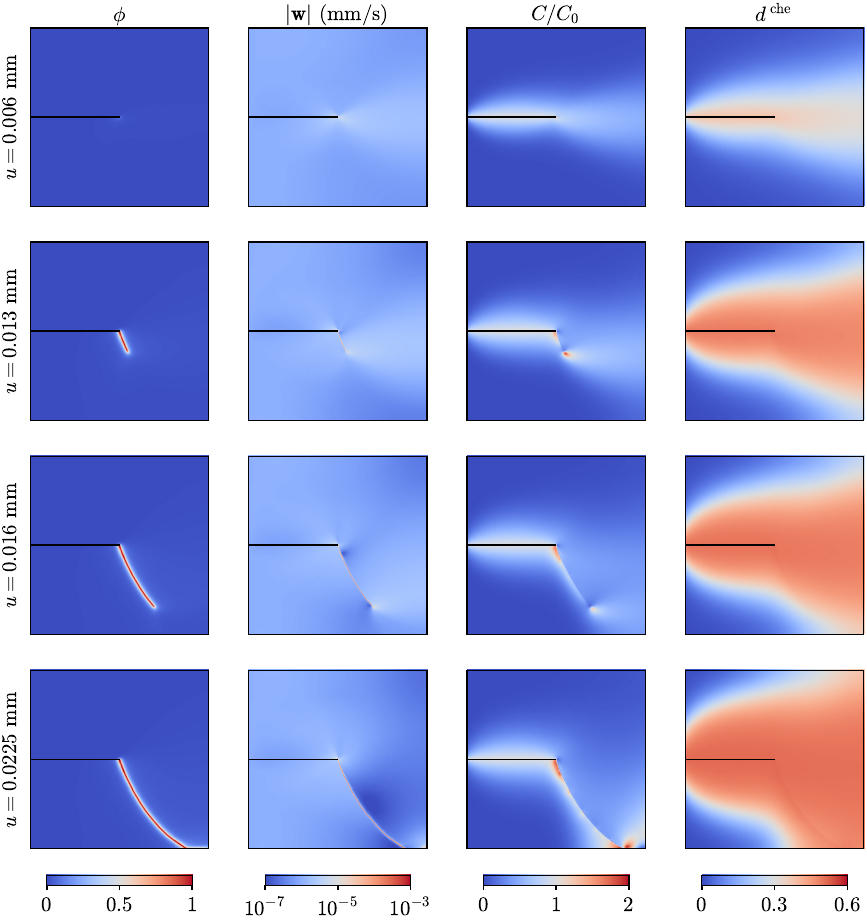}
  \caption{Simple shear, CHM model with $q_w = 10^{-6}$~mm/s: phase field, magnitude of the fluid velocity, normalized CO$_2$ concentration, and chemical damage at four displacements.}
  \label{fig:shear_fields}
\end{figure}

Fig.~\ref{fig:shear_fields} shows the evolution in the CHM model with $q_w = 10^{-6}$~mm/s. As in tension, the flow carries the CO$_2$ from the slit faces toward the right edge before the crack initiates. The crack then curves from the slit tip toward the bottom edge and becomes the preferential flow path along which the Darcy flux localizes. The CO$_2$ and the chemical damage follow the crack, and the chemically damaged zone therefore extends toward the bottom edge. The chemical damage is again spread over a wide zone, for the reasons discussed in Section~\ref{sec:tension_physics}. As in tension, the stress-assisted drift concentrates the CO$_2$ at the crack tip and along the crack, where it reaches about twice the prescribed value $C_0$. Unlike in tension, the crack grows stably over many increments, so this coupling has to be resolved along the whole softening branch rather than in a single increment.

\subsubsection{Solver Performance}
\label{sec:shear_solvers}
\begin{figure}[t]
\centering
\includegraphics[scale=0.87]{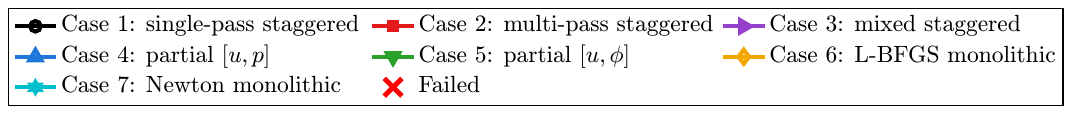}\\[2pt]
\begin{subfigure}[b]{0.49\linewidth}\centering\includegraphics[scale=0.87]{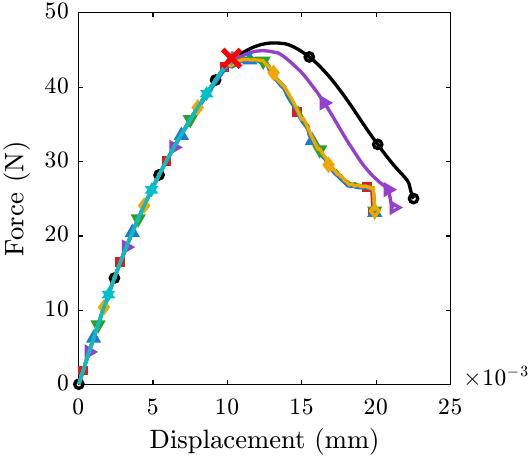}\caption{}\end{subfigure}\hfill
\begin{subfigure}[b]{0.49\linewidth}\centering\includegraphics[scale=0.87]{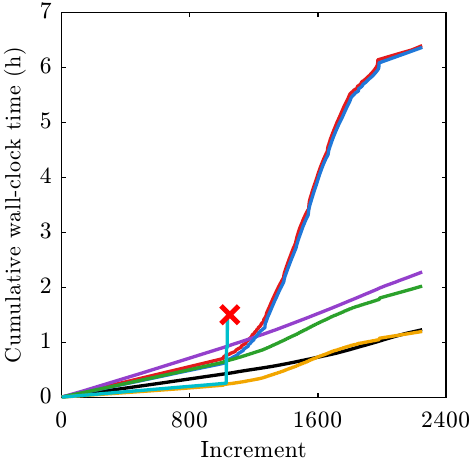}\caption{}\end{subfigure}
\caption{Simple shear: (a) force--displacement curves and (b) cumulative wall-clock time.}
\label{fig:shear_fd}
\end{figure}

\begin{figure}[!t]
  \centering
  \begin{subfigure}[c]{0.99\linewidth}
    \centering
    \includegraphics[width=\linewidth]{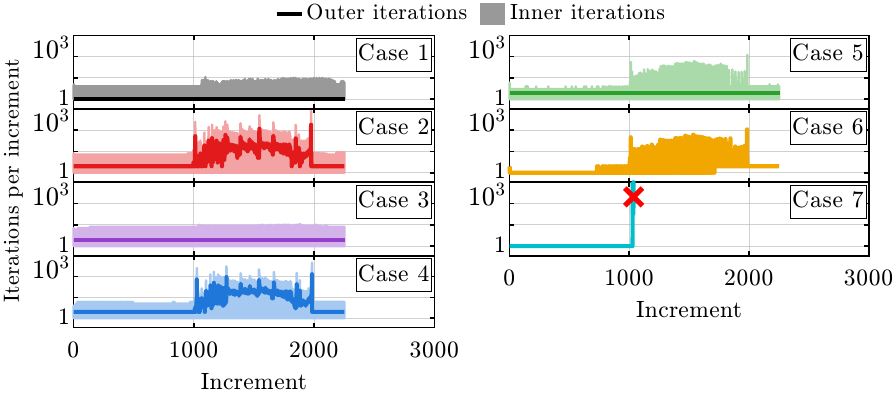}
    \caption{}
  \end{subfigure}\\[16pt]
  \begin{subfigure}{\linewidth}
    \centering
    \includegraphics[width=0.99\linewidth]{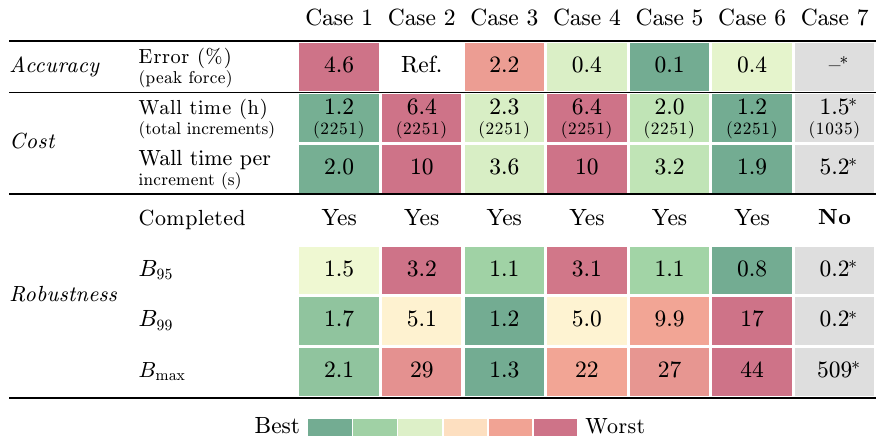}
    \caption{}
  \end{subfigure}
  \caption{Simple shear: (a) number of outer and inner iterations per increment and (b) robustness matrix. $^*$Did not complete.}
  \label{fig:shear_iters}
\end{figure}

Fig.~\ref{fig:shear_fd} shows the force--displacement curves of the seven schemes. All schemes give the same response until the crack starts to grow. Cases~2 and~4--6 converge the coupled residual within each increment and give practically identical curves, with peak forces within $0.5\%$ of each other (Fig.~\ref{fig:shear_iters}b). The force decreases progressively as the crack curves toward the bottom edge. In Cases~1 and~3, the crack growth lags and affects the whole softening branch. Both cases reach a higher peak force at a larger displacement and soften more slowly. Their peak forces exceed those of Case~2 by $4.6\%$ and $2.2\%$, respectively. Case~7 does not converge shortly before the peak load and does not complete the test.

Fig.~\ref{fig:shear_iters} shows the cost. All completed cases need the same number of increments, so their cost differs only in the cost per increment. Case~6 is the fastest, with $1.2$~h, followed by Case~5 with $2.0$~h. Cases~2 and~4 need $6.4$~h each, about three times the cost of Case~5, because they need many passes in most increments once the crack grows (Fig.~\ref{fig:shear_iters}a), and their wall-clock time grows steeply from the onset of cracking (Fig.~\ref{fig:shear_fd}b). Cases~1 and~3 need $1.2$ and $2.3$~h, about the same as Cases~6 and~5. Compared with tension, the effort is spread over the softening branch rather than concentrated in one increment. The most demanding increment of Cases~2,~4, and~6 needs only about $100$--$200$ outer iterations, against several hundred to over a thousand in tension, but such increments recur as long as the crack grows.

Case~7 does not converge shortly before the peak load and stops after $1.5$~h. It is the only scheme that does not complete the test. Among the completed cases, Cases~2 and~4 have frequent bursts, with $B_{95} \approx 3$ and $B_{99} \approx 5$, since their passes increase whenever the crack grows. Cases~5 and~6 need only a few iterations in most increments and have rare bursts, with $B_{99}$ of $10$--$17$ and $B_{\max}$ of $27$--$44$. Cases~1 and~3 have no bursts, with $B_{\max} \le 2.1$, because the lagged history variable removes the coupling between the crack and the other fields within an increment.

In shear, the schemes therefore differ in cost and robustness, not only in accuracy. Cases~6 and~5 give the converged response at the lowest cost, and Cases~2 and~4 give the same response at about three times the cost. Cases~1 and~3 are cheap per increment but overestimate the peak force and would require a much smaller time step to capture the same softening response.

\subsection{Dissolution-Assisted Hydraulic Fracture}
\label{sec:clavijo}

\begin{figure}[!t]
  \centering
  \includegraphics[width=0.99\linewidth]{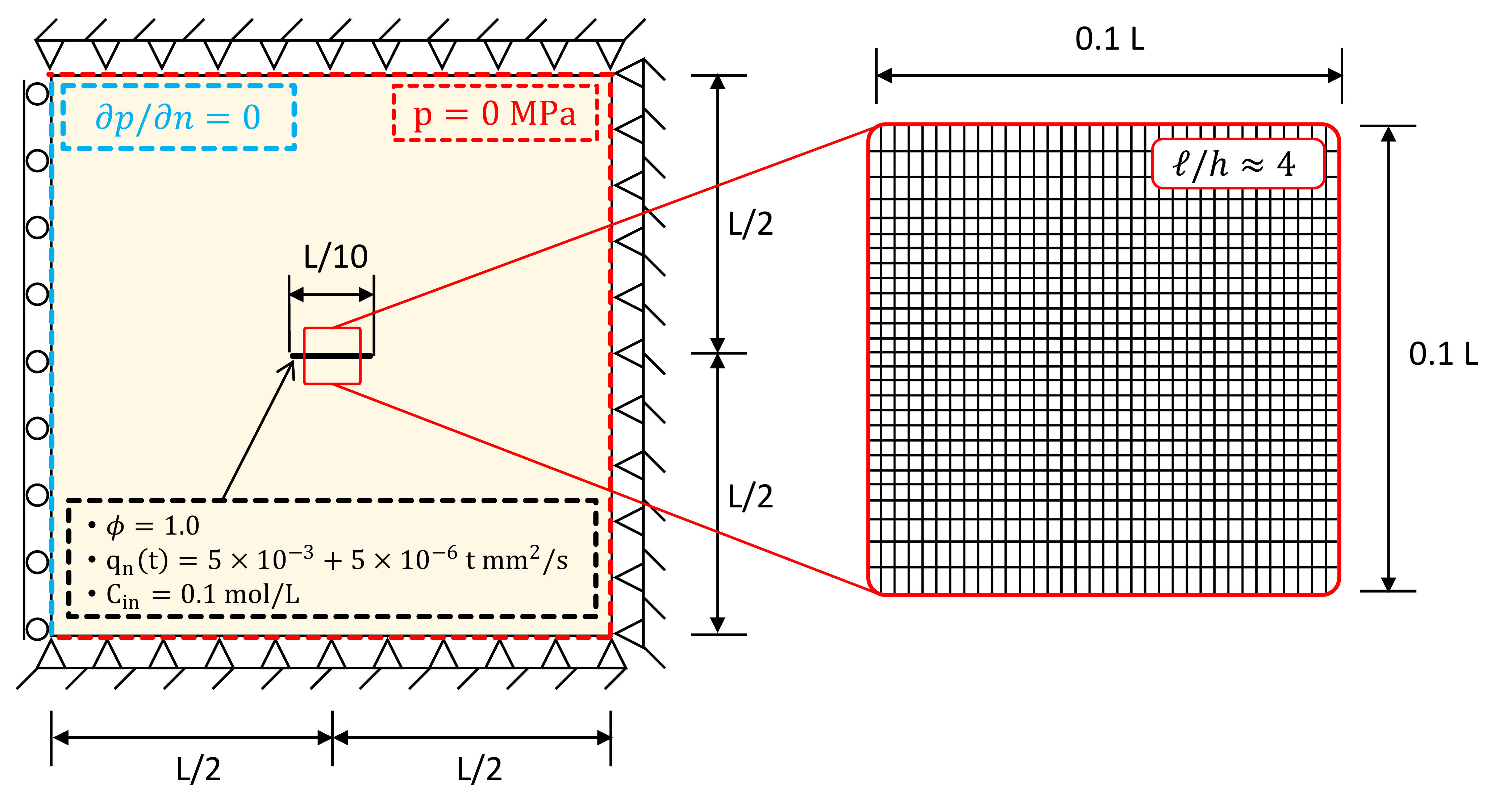}
  \caption{Dissolution-assisted hydraulic fracture: geometry, boundary conditions, and mesh.}
  \label{fig:clavijo_setup}
\end{figure}

The last problem is a dissolution-assisted hydraulic fracture inspired by Clavijo et al.~\cite{clavijo2022coupled}, who injected CO$_2$-rich water into a pre-existing crack in a calcite-cemented sandstone. The geometry, loading, and chemistry are modified here. In this problem, all four fields are strongly coupled. The injected fluid pressurizes and opens a crack. The crack enhances permeability and CO$_2$ transport, and calcite dissolution degrades the rock ahead of the crack. Fig.~\ref{fig:clavijo_setup} shows the setup. The domain is a square of side $L = 1$~m. A source region $\Omega_s$ of $100 \times 10$~mm at its center contains a pre-existing crack. Fluid is injected into it at the total rate,
\begin{equation}
Q(t) = 5 \times 10^{-3} + 5 \times 10^{-6}\, t \quad \text{mm}^2/\text{s}
\label{eq:clavijo_rate}
\end{equation}
with $t$ in seconds and a maximum rate of 0.5~mm$^2$/s, distributed uniformly over the source region, i.e., $q_m = Q(t)/|\Omega_s|$ in $\Omega_s$. The injected fluid carries CO$_2$ at the concentration $C_{\text{in}} = 0.1$~mol/L. The crack propagates horizontally from both ends of the source region. The left edge is impermeable, with its horizontal displacement constrained. The right, top, and bottom edges are clamped, $\mathbf{u} = \mathbf{0}$, and drained, $p = 0$. The mesh is refined along the crack path and coarsened toward the boundaries, as shown in the zoomed view of Fig.~\ref{fig:clavijo_setup}, and the parameters are listed in Table~\ref{tab:parameters}. The time step is adaptively reduced when an increment does not converge. The simulation ends at $t = 10^5$~s.

\subsubsection{Evolution of the Coupled Processes}
\label{sec:clavijo_physics}
\begin{figure}[!t]
  \centering
  \includegraphics[width=0.99\linewidth]{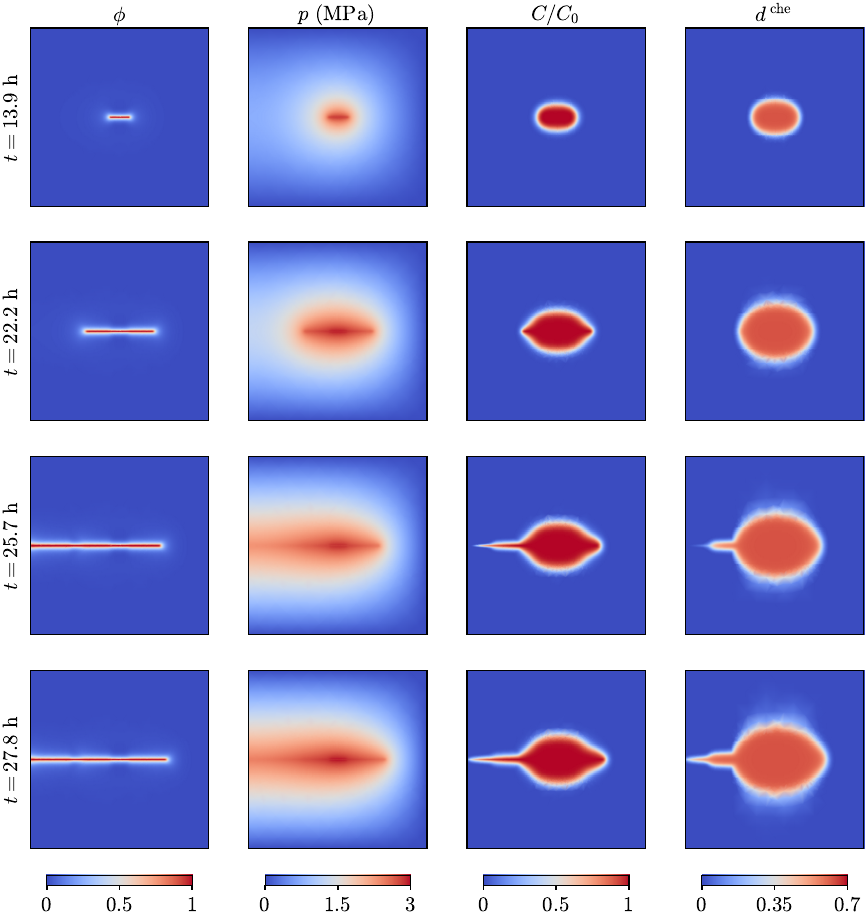}
  \caption{Dissolution-assisted hydraulic fracture, Case~7: phase field, pore pressure, normalized CO$_2$ concentration, and chemical damage at four times.}
  \label{fig:clavijo_fields}
\end{figure}

Fig.~\ref{fig:clavijo_fields} shows how the crack, the pressure, the normalized CO$_2$ concentration, and the chemical damage evolve for Case~7, as an example of the converged schemes. The crack first grows symmetrically from both ends of the source region, and the CO$_2$ and the chemical damage follow it closely. At about $22.5$~h of simulated time, the left branch suddenly propagates to the left boundary, while the right branch keeps growing slowly. Unlike in the tension and shear tests, the crack is driven by the fluid pressure itself, so the displacement, pressure, phase field, and concentration remain coupled throughout the crack growth.

\subsubsection{Solver Performance}
\label{sec:clavijo_solvers}
\begin{figure}[t]
\centering
\includegraphics[scale=0.99]{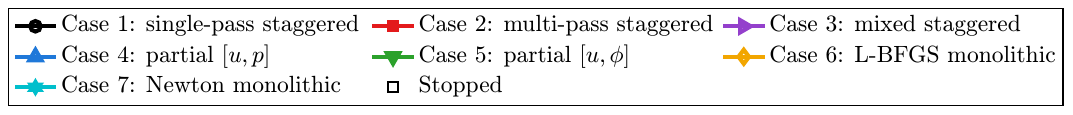}\\[2pt]
\begin{subfigure}[b]{0.49\linewidth}\centering\includegraphics[scale=0.99]{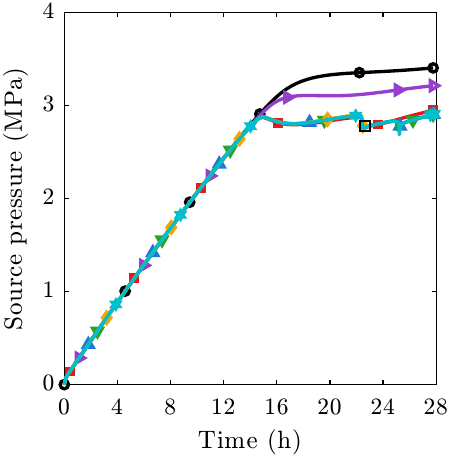}\caption{}\end{subfigure}\hfill
\begin{subfigure}[b]{0.49\linewidth}\centering\includegraphics[scale=0.99]{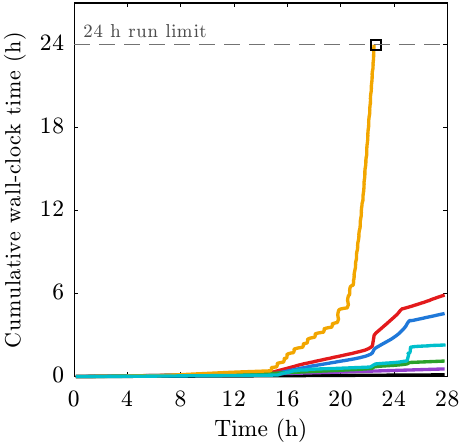}\caption{}\end{subfigure}
\caption{Dissolution-assisted hydraulic fracture: (a) pressure in the source region and (b) cumulative wall-clock time.}
\label{fig:clavijo_fd}
\end{figure}

\begin{figure}[!t]
  \centering
  \begin{subfigure}[c]{0.99\linewidth}
    \centering
    \includegraphics[width=\linewidth]{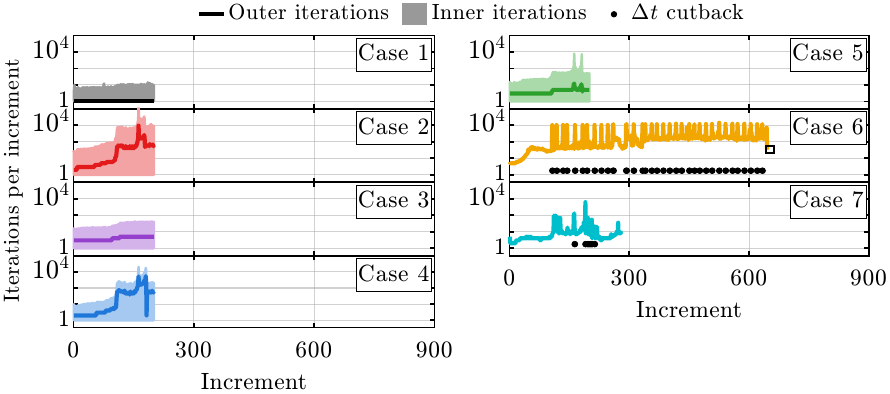}
    \caption{}
  \end{subfigure}\\[16pt]
  \begin{subfigure}{\linewidth}
    \centering
    \includegraphics[width=0.99\linewidth]{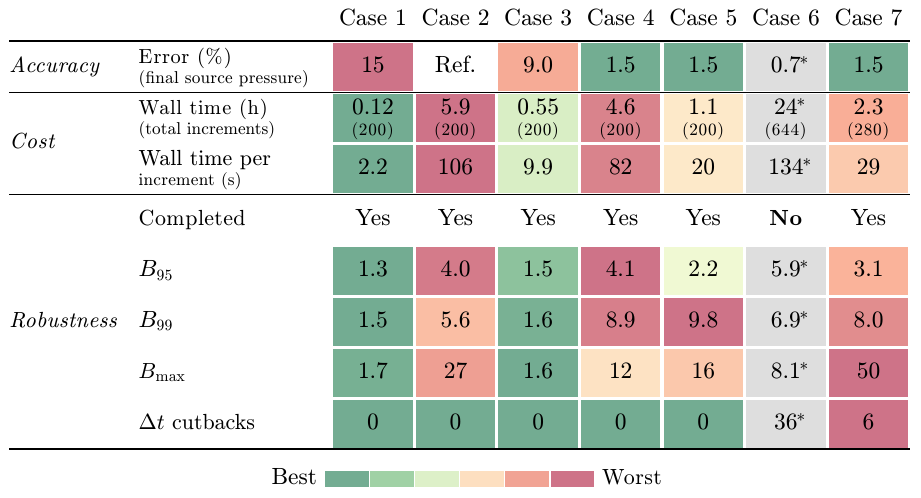}
    \caption{}
  \end{subfigure}
  \caption{Dissolution-assisted hydraulic fracture: (a) number of outer and inner iterations per increment and (b) robustness matrix. $^*$Did not complete.}
  \label{fig:clavijo_iters}
\end{figure}

Fig.~\ref{fig:clavijo_fd}a shows the pressure in the source region. The pressure first increases almost linearly as the fluid is injected, until the crack starts to grow. Afterward, it remains nearly constant because the injected fluid fills the volume of the growing crack. A small drop marks a sudden extension of the crack. Cases~2 and~4--7 converge the coupled residual within each increment and give practically the same pressure history, with Cases~4, 5, and~7 within $1.5\%$ of Case~2 (Fig.~\ref{fig:clavijo_iters}b). As in the tension and shear tests, Cases~1 and~3 delay crack growth. Their pressure therefore keeps rising and ends about $15\%$ and $9\%$ above that of Case~2.

Fig.~\ref{fig:clavijo_iters} shows the cost. Case~5 is the fastest of the accurate cases, with $1.1$~h. Case~7 needs $2.3$~h, about twice as long, and Cases~2 and~4 need $5.9$ and $4.6$~h, four to five times as long. Unlike in tension and shear, the cost per increment of Cases~2 and~4 is high throughout crack growth, at about $80$--$110$~s, compared with $20$--$30$~s for Cases~5 and~7, due to strong hydro-mechanical coupling. Cases~1 and~3 need only $0.12$ and $0.55$~h, but delay crack growth. Case~6 has the highest cost per increment, which rises steeply as the crack grows (Fig.~\ref{fig:clavijo_fd}b), and it reaches the $24$~h limit after more than three times as many increments as Cases~1--5.

Case~6 is the only scheme that does not complete the test. It stalls in the sudden crack extension at about $22.5$~h of simulated time, with repeated time-step cutbacks. Cases~1--5 complete the test with the initial time step, without cutbacks. Case~7 needs six time-step cutbacks, with time steps down to about $1$~s, and about $40\%$ more increments. The iteration effort concentrates where the crack grows (Fig.~\ref{fig:clavijo_iters}a). Cases~2 and~4 have the most frequent bursts, with $B_{95} \approx 4$, above all in the increments in which the crack extends suddenly. Case~5 has rare bursts, with the largest $B_{99}$ of $9.8$, and Case~7 the largest single burst, with $B_{\max} = 50$. Cases~1 and~3 have no bursts, with $B_{\max} < 2$.

In this strongly coupled problem, the schemes therefore differ in cost and robustness. Case~5 is the most efficient accurate scheme, Case~7 a robust but slower alternative, and Cases~2 and~4 are reliable but expensive. Case~6 is not practical here. Cases~1 and~3 are cheap per increment but delay crack growth and would require a much smaller time step to capture the same pressure history.

\subsection{Overall Assessment}
\label{sec:overall}
\begin{figure}[t!]
  \centering
  \includegraphics[width=\linewidth]{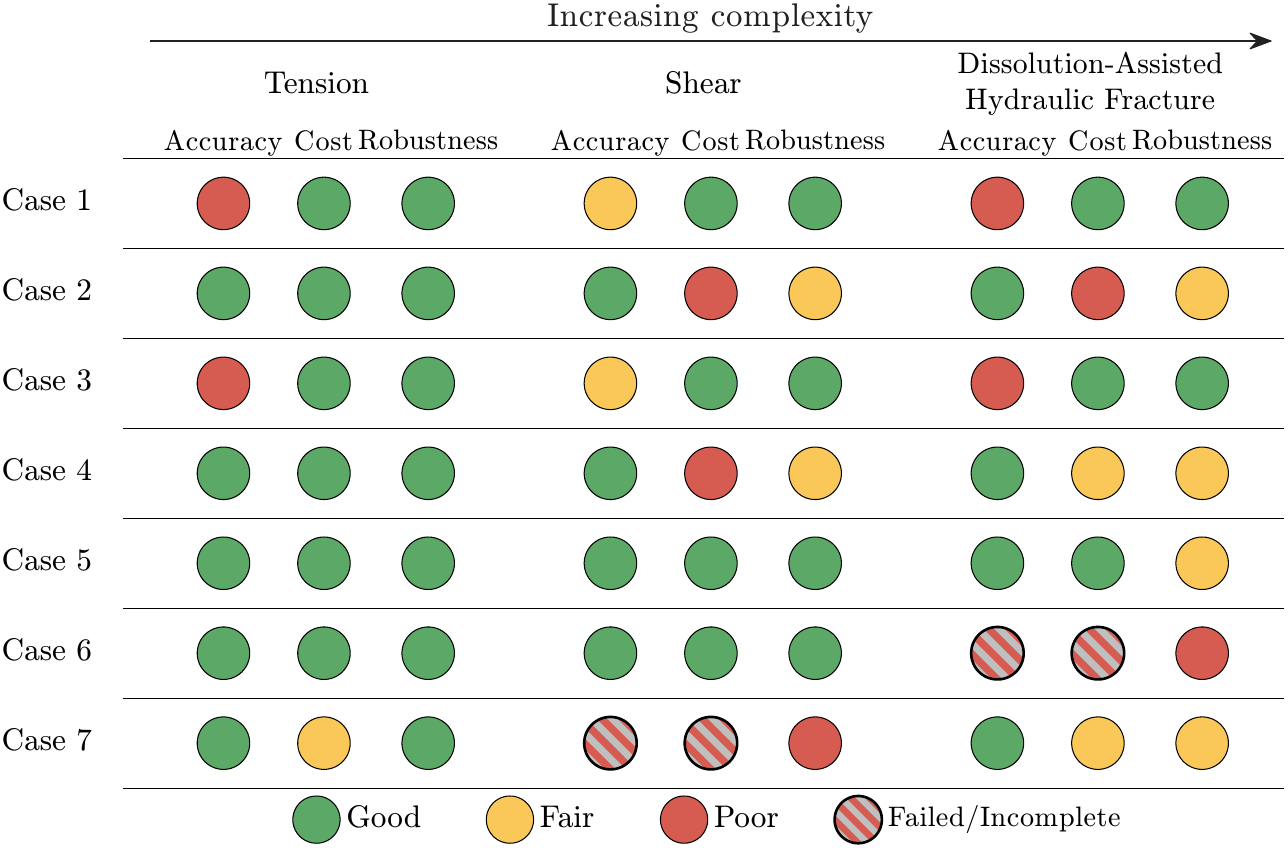}
  \caption{Rating of the accuracy, cost, and robustness of the seven schemes in the three problems.}
  \label{fig:overall}
\end{figure}

Fig.~\ref{fig:overall} summarizes the performance of the seven schemes in the three problems, ordered by increasing complexity. Tension involves a single unstable crack extension, shear a gradually curving crack, and the hydraulic fracture problem a crack driven by flow and dissolution, in which all four fields are strongly coupled. This order is confirmed by the multi-pass scheme, Case~2, which needs on average $2.5$, $6.8$, and $42$ outer passes per increment in the three problems. For each problem, the accuracy, cost, and robustness of every scheme are rated as good, fair, or poor. The accuracy is good for an error of at most $1.5\%$, fair up to $5\%$, and poor above. The cost is good for a total wall-clock time of at most twice that of the fastest accurate scheme, fair up to five times, and poor above. The robustness is good for a completed simulation with $B_{95} \le 2$, fair for a completed simulation with more frequent bursts, and poor for a simulation that does not complete. The accuracy and cost of a simulation that does not complete are not rated and are marked as failed.

Only Case~5 is rated good or fair in every measure and problem, and its robustness drops to fair only in the hydraulic fracture problem. Case~6 is rated good in all measures in tension and shear but fails in the hydraulic fracture problem. Cases~1 and~3 are cheap and complete every test, but their accuracy is poor in tension and in the hydraulic fracture problem and fair in shear. Their error decreases with the time step~\cite{alaleeli2026}, but a time step small enough to match the converged schemes would offset their low cost per increment. The cost of Case~2 becomes poor and its robustness fair once the complexity increases. Case~4 follows the same trend, with a lower cost in the hydraulic fracture problem. Case~7 fails in shear, and its cost and robustness are fair in the hydraulic fracture problem. These ratings support the recommendations of Section~\ref{sec:conclusions}.

%---------------------------------------------------------------%
\section{Conclusions}
\label{sec:conclusions}
This study investigated seven solution schemes, Cases~1--7 of Table~\ref{tab:solver_summary}, for a four-field chemo-hydro-mechanical phase-field model of fracture in reactive porous media. The model couples the displacement, pore pressure, concentration of dissolved CO$_2$, and phase field. All schemes share the same formulation, discretization, and solver settings in deal.II~\cite{dealii}, so differences in the results stem from the solution scheme alone. They were evaluated in terms of their accuracy, computational cost, and robustness on simple tension, simple shear, and dissolution-assisted hydraulic fracture problems. Fig.~\ref{fig:overall} summarizes this evaluation, and the main conclusions are as follows.
\begin{enumerate}[label=(\roman*)]
  \item The chemistry controls the strength in the tension and shear tests, whereas the hydro-mechanical coupling alone has almost no effect. Dissolution lowers the peak force by about $20$--$25\%$ when the CO$_2$ spreads without fluid flow. The fluid flow carries the CO$_2$ ahead of the slit, so the chemical damage forms along the crack path before the crack initiates, and a faster influx narrows the damaged zone and raises the peak force. In the hydraulic fracture problem, the crack is driven by the fluid pressure, and all four fields remain coupled throughout the crack growth.
  \item The multi-pass staggered (Case~2), partially staggered (Cases~4 and~5), and monolithic (Cases~6 and~7) schemes solve the fully coupled equations within each increment and give the same solution. The single-pass (Case~1) and mixed (Case~3) staggered schemes drive the phase field with the history variable of the previous increment, so crack growth lags the loading by one increment. This lag postpones failure, raises the peak force in shear, and overestimates the pressure buildup in the hydraulic fracture problem. Cases~1 and~3 are cheap per increment, but would require a much smaller time step to capture the same crack growth.
  \item No scheme is the cheapest in all tests. Case~6 is the cheapest converged scheme in tension and shear, where the hydro-mechanical coupling is weak, but it does not complete the strongly coupled hydraulic fracture problem within the wall-clock limit. Case~5 completes all tests at close to the lowest cost in each. Cases~2 and~4 are the most expensive whenever the crack grows gradually.
  \item Wall-clock time alone does not reveal robustness. Cases~2 and~4--7 concentrate their effort in the increments in which the crack grows. In tension, this is the single increment of unstable crack propagation. In shear, the most demanding increment needs about an order of magnitude fewer outer iterations, but such increments recur throughout the softening. Case~7 completes the tension test and the hydraulic fracture problem, the latter with a few cutbacks, but does not converge shortly before the peak load in shear.
\end{enumerate}

Two practical workflows follow. When several schemes can be tested, Case~1 serves for screening of the pre-peak response, but its post-peak response should be verified by time-step refinement or against a scheme that converges the coupling. Case~6 provides the coupled solution at the lowest cost when the hydro-mechanical coupling is weak, as in the tension and shear tests. When a single scheme must be chosen, Case~5 is the most balanced choice in the present tests, since it completes all tests at close to the lowest cost in each.

These conclusions apply to the present two-dimensional implementation, the analytical dissolution model, the discretizations, and the loading rates investigated. Future work should examine three-dimensional problems, multi-species reactive transport, and the parallel scaling of the schemes on larger meshes.
\FloatBarrier
%---------------------------------------------------------------%
\section*{CRediT authorship contribution statement}
\textbf{Mohamed Elkhodbia:} Methodology, Software, Validation, Formal analysis, Investigation, Data curation, Visualization, Writing -- original draft, Writing -- review \& editing.
\textbf{Maithah M. Alaleeli:} Investigation, Data curation, Visualization, Writing -- original draft, Writing -- review \& editing.
\textbf{Mostafa E. Mobasher:} Conceptualization, Methodology, Supervision, Funding acquisition, Resources, Writing -- review \& editing.

\section*{Declaration of competing interest}
The authors declare that they have no conflict of interest.

\section*{Data availability}
Data will be made available on request.

\section*{Acknowledgements}
This work was partially supported by the Sand Hazards and Opportunities for Resilience, Energy, and Sustainability (SHORES) Center, funded by Tamkeen under the NYU Abu Dhabi Research Institute Award CG013, and by the NYUAD Kawader Program. The authors also acknowledge the support of the NYUAD Center for Research Computing, which provided resources, services, and staff expertise that contributed to this work.

\appendix

\section{Jacobian Blocks}
\label{app:jacobian}
This appendix gives the blocks of the Jacobian of \eqref{eq:global_jacobian} obtained by differentiating the element residuals of \eqref{eq:residual_blocks}. With $\bm{\sigma}_0^+$ the tensile stress of the intact material in Voigt form, $\mathbb{C}_0^\pm = \partial\bm{\sigma}_0^\pm/\partial\bm{\epsilon}$ the tangents of the spectral split, and $\bm{m}$ the Voigt form of the identity, the blocks of the momentum balance read
\begin{subequations}
\label{eq:jac_u}
\begin{align}
    \bm{J}_{uu} &= \int_{\Omega^e} (1-d^{\mathrm{che}})\, \bm{B}_u^\mathrm{T} \big[ g(\phi)\, \mathbb{C}_0^+ + \mathbb{C}_0^- \big] \bm{B}_u\, \mathrm{d}\Omega, \label{eq:Juu} \\
    \bm{J}_{up} &= -\int_{\Omega^e} \alpha\, \bm{B}_u^\mathrm{T} \bm{m}\, \bm{N}_p\, \mathrm{d}\Omega, \label{eq:Jup} \\
    \bm{J}_{u\phi} &= \int_{\Omega^e} \bm{B}_u^\mathrm{T} \Big[ (1-d^{\mathrm{che}})\, g'(\phi)\, \bm{\sigma}_0^+ - p\, \frac{\partial \alpha}{\partial \phi}\, \bm{m} \Big] \bm{N}_\phi\, \mathrm{d}\Omega, \label{eq:Judd}
\end{align}
\end{subequations}
where $g'(\phi) = -2(1-\phi)$. The blocks of the fluid mass balance, which is multiplied by $\Delta t$, read
\begin{subequations}
\label{eq:jac_p}
\begin{align}
    \bm{J}_{pu} &= \int_{\Omega^e} \Big[ \alpha\, \bm{N}_p^\mathrm{T} \bm{m}^\mathrm{T} \bm{B}_u + \frac{\Delta t}{\mu_f}\, \bm{B}_p^\mathrm{T}\, \bm{\mathcal{K}}_u \Big] \mathrm{d}\Omega, \label{eq:Jpu} \\
    \bm{J}_{pp} &= \int_{\Omega^e} \Big[ \frac{1}{M}\, \bm{N}_p^\mathrm{T} \bm{N}_p + \frac{\Delta t}{\mu_f}\, \bm{B}_p^\mathrm{T} \bm{\kappa}\, \bm{B}_p \Big] \mathrm{d}\Omega + \bm{J}_p^{\mathrm{stab}}, \label{eq:Jpp} \\
    \bm{J}_{p\phi} &= \int_{\Omega^e} \Big( \frac{\partial \alpha}{\partial \phi}\, \mathrm{tr}\,\bm{\epsilon} + p\, \frac{\partial (1/M)}{\partial \phi} \Big) \bm{N}_p^\mathrm{T} \bm{N}_\phi\, \mathrm{d}\Omega \nonumber \\
    &\quad + \int_{\Omega^e} \frac{\Delta t}{\mu_f}\, \bm{B}_p^\mathrm{T} \frac{\partial \bm{\kappa}}{\partial \phi} \big( \nabla p - \rho_f \mathbf{g} \big) \bm{N}_\phi\, \mathrm{d}\Omega, \label{eq:Jpd}
\end{align}
\end{subequations}
where $\bm{J}_p^{\mathrm{stab}}$ is the derivative of \eqref{eq:ppp}, and the last term of $\bm{J}_{p\phi}$ vanishes for the strain-driven permeability of \eqref{eq:permeability}. The matrix $\bm{\mathcal{K}}_u$ contains the strain derivative of the permeability applied to the pressure gradient. Its column associated with a nodal displacement $j$ is $(\partial\bm{\kappa}/\partial\bm{\epsilon})[\bm{B}_{u,j}]\, (\nabla p - \rho_f \mathbf{g})$, evaluated at each quadrature point on the active branches of \eqref{eq:permeability}.
The blocks of the phase-field equation read
\begin{subequations}
\label{eq:jac_d}
\begin{align}
        \bm{J}_{\phi u} &= \int_{\Omega^e} \bm{N}_\phi^\mathrm{T}\, g'(\phi)\, \chi_{\mathcal{H}} \Big[ (1-d^{\mathrm{che}})\, \bm{\sigma}_0^{+\mathrm{T}} + (1-\alpha_m)\, p\, \bm{m}^\mathrm{T} \Big] \bm{B}_u\, \mathrm{d}\Omega, \label{eq:Jdu} \\
    \bm{J}_{\phi p} &= \int_{\Omega^e} g'(\phi)\, \chi_{\mathcal{H}}\, (1-\alpha_m) \Big( \frac{p}{K_s} + \mathrm{tr}\,\bm{\epsilon} \Big) \bm{N}_\phi^\mathrm{T} \bm{N}_p\, \mathrm{d}\Omega, \label{eq:Jdp} \\
    \bm{J}_{\phi\phi} &= \int_{\Omega^e} \Big[ G_c \ell\, \bm{B}_\phi^\mathrm{T} \bm{B}_\phi + \Big( \frac{G_c}{\ell} + \frac{\eta}{\Delta t} + 2\mathcal{H} \Big) \bm{N}_\phi^\mathrm{T} \bm{N}_\phi \Big] \mathrm{d}\Omega, \label{eq:Jdd}
\end{align}
\end{subequations}
with $\chi_{\mathcal{H}} = 1$ where the bracket of \eqref{eq:history_chem} exceeds $\mathcal{H}^{n}$ and $\chi_{\mathcal{H}} = 0$ otherwise. It is also zero in Cases~1 and~3, where the history variable is frozen. The term $p/K_s$ in $\bm{J}_{\phi p}$ vanishes where $\alpha < \Phi_m$.

Finally, the transport block reads
\begin{equation}
\begin{aligned}
\bm{J}_{CC} = {}& \int_{\Omega^e} \Big[ \frac{\Phi_f}{\Delta t}\, \bm{N}_C^\mathrm{T} \bm{N}_C + \Phi_f\, \bm{B}_C^\mathrm{T} \bm{D}_h \bm{B}_C - \Phi_f D \beta_H\, \bm{B}_C^\mathrm{T} \nabla\sigma_H\, \bm{N}_C - \bm{B}_C^\mathrm{T} \mathbf{w}\, \bm{N}_C \Big] \mathrm{d}\Omega \\
& + \int_{\Omega^e} \frac{\partial \Phi_f}{\partial C} \Big[ \frac{C}{\Delta t}\, \bm{N}_C^\mathrm{T} + D\, \bm{B}_C^\mathrm{T} \big( \nabla C - \beta_H C\, \nabla\sigma_H \big) \Big] \bm{N}_C\, \mathrm{d}\Omega \\
& + \int_{\Omega^e} \Phi_f\, \frac{\partial D}{\partial C}\, \bm{B}_C^\mathrm{T} \big( \nabla C - \beta_H C\, \nabla\sigma_H \big) \bm{N}_C\, \mathrm{d}\Omega + \bm{J}_C^{\mathrm{stab}},
\end{aligned}
\label{eq:Jcc}
\end{equation}
where $\beta_H = \bar{V}/(R T_0)$ and $\bm{J}_C^{\mathrm{stab}}$ is the derivative of \eqref{eq:supg} with $\tau_C$ and $\mathbf{v}$ held fixed. The porosity of \eqref{eq:transport_porosity} depends on $C$ through $\Phi_m$, both directly and through the Biot modulus in $\zeta$, so that
\begin{equation}
\frac{\partial \Phi_f}{\partial C} = \left( 1 + p\, \frac{\partial (1/M)}{\partial \Phi_m} \right) \frac{\partial \Phi_T}{\partial C}
\label{eq:dPhif_dC}
\end{equation}
with $\partial(1/M)/\partial\Phi_m = 1/K_f - 1/K_s$ where $\alpha > \Phi_m$, and $1/K_f$ otherwise. The derivative of $\Phi_T$ follows from the chain $C \to \mathrm{pH} \to R_{\mathrm{Ca}} \to \Phi_T$ of Eqns.~\originaleqref{eq:pH}, \originaleqref{eq:dissolution_rate}, and~\originaleqref{eq:X_update},
\begin{equation}
\begin{aligned}
\frac{\partial \Phi_T}{\partial C}
= {}& \underbrace{A(X^n)\, \bar{V}_{\mathrm{cal}}\, \Delta t}_{\partial\Phi_T/\partial R_{\mathrm{Ca}}}\;
\underbrace{\ln(10)\, R_{\mathrm{Ca}} \big( 0.112\, \mathrm{pH} - 1.0218 \big)}_{\partial R_{\mathrm{Ca}}/\partial \mathrm{pH}} \\
& \times \underbrace{\left( -\frac{K_h K_{a1}}{2 \ln(10) \big( K_w + K_h K_{a1} C \big)} \right)}_{\partial \mathrm{pH}/\partial C}
\end{aligned}
\label{eq:dPhiT_dC}
\end{equation}
which vanishes where the excess rate is zero or the calcite is exhausted. The diffusivity of \eqref{eq:diffusivity} depends on $C$ only through the connected porosity, so that
\begin{equation}
\frac{\partial D}{\partial C} = 2 D_0\, \Phi_e\, \frac{\partial \Phi_e}{\partial \Phi_f}\, \frac{\partial \Phi_f}{\partial C}, \qquad
\frac{\partial \Phi_e}{\partial \Phi_f} = a_e \beta_e \big( \Phi_f - \Phi_c \big)^{\beta_e - 1}
\label{eq:dD_dC}
\end{equation}
where the first argument of the maximum in \eqref{eq:diffusivity} is active and $\Phi_f > \Phi_c$, and $\partial D/\partial C = 0$ otherwise.

\FloatBarrier
\setcounter{table}{0}\renewcommand{\thetable}{B.\arabic{table}}
\section{Solver Settings for Each Solution Scheme}
\label{app:solver_settings}
\subsection{Settings of the Solution schemes}
\label{app:settings}
Table~\ref{tab:solver_settings} lists, for each scheme of Table~\ref{tab:solver_summary}, the nonlinear solver used in each group, the Jacobian blocks retained between fields, the line search, and the acceleration of the passes. All schemes use the same residual tolerances, cutback rule, and nominal time step. A failed increment is repeated with the time step reduced by a factor of $0.5$ in tension and shear and $0.2$ in the hydraulic fracture problem. After three consecutive converged increments, the time step is increased by a factor of $1.5$ and $1.4$, respectively. The off-diagonal blocks are listed per group, and all diagonal blocks are retained. The linear systems of the diagonal blocks are solved with Krylov methods preconditioned by algebraic multigrid (AMG), except for the transport block, for which an incomplete LU factorization is used as preconditioner. When off-diagonal blocks are retained in a group, the coupled system is solved with flexible GMRES, preconditioned by a block preconditioner built from the multigrid preconditioners of the individual blocks.

\begin{table}[h!]
  \centering
  \caption{Settings of the seven solution schemes.}
  \label{tab:solver_settings}
    \fontsize{10}{12}\selectfont
  \setlength{\tabcolsep}{4pt}
  \renewcommand{\arraystretch}{1.3}
  \begin{tabularx}{\textwidth}{@{}>{\centering\arraybackslash}p{1.2cm} >{\centering\arraybackslash}p{2.6cm} >{\centering\arraybackslash}X >{\centering\arraybackslash}X >{\centering\arraybackslash}p{2.6cm} >{\centering\arraybackslash}p{3cm}@{}}
    \toprule
    Case \# & Groups & Solver per group & Off-diagonal blocks & Line search & Acceleration \\
    \midrule
    1 & $[u]\,[\phi]\,[p]\,[C]$ & Newton & none & backtracking ($u$) & none \\
    2 & $[p]\,[u]\,[\phi]\,[C]$ & Newton & none & backtracking ($u$) & Anderson/over-relaxation \\
    3 & $[u]\,[\phi]\,[p]\,[C]$ & Newton & none & secant & Anderson/over-relaxation \\
    4 & $[u, p]\,[\phi]\,[C]$ & Newton & $\bm{J}_{up}$, $\bm{J}_{pu}$ & bisection & Anderson/over-relaxation \\
    5 & $[u, \phi]\,[p]\,[C]$ & L-BFGS ($[u, \phi]$), Newton ($p$, $C$) & none & secant & Anderson/over-relaxation \\
    6 & $[u, p, \phi, C]$ & L-BFGS & none & secant & none \\
    7 & $[u, p, \phi, C]$ & Newton & $\bm{J}_{up}$, $\bm{J}_{pu}$, $\bm{J}_{u\phi}$, $\bm{J}_{\phi u}$, $\bm{J}_{p\phi}$, $\bm{J}_{\phi p}$ & bisection & none \\
    % \midrule
    % \multicolumn{6}{@{}c@{}}{Residual tolerances, all cases:\quad
    %   $\mathrm{tol}_u = 5 \times 10^{-3}$,\quad
    %   $\mathrm{tol}_p = 1 \times 10^{-3}$,\quad
    %   $\mathrm{tol}_\phi = 5 \times 10^{-5}$,\quad
    %   $\mathrm{tol}_C = 1 \times 10^{-7}$} \\
    \bottomrule
  \end{tabularx}
\end{table}

\subsection{Stabilization}
\label{app:stabilization}
The polynomial pressure projection term of White and Borja~\cite{white2008stabilized} added to the pressure residual of \eqref{eq:Rp} reads
\begin{equation}
R_p^{\mathrm{stab}} = \frac{\tau_p}{2G} \int_\Omega \big( \delta p - \overline{\delta p} \big) \Big[ \big( p - p^n \big) - \big( \overline{p} - \overline{p}^n \big) \Big] \mathrm{d}\Omega
\label{eq:ppp}
\end{equation}
where the overbar denotes the cell average and $\tau_p$ is a dimensionless stabilization parameter. The SUPG term of Brooks and Hughes~\cite{brooks1982streamline} added to the CO$_2$ residual of \eqref{eq:Rc} reads
\begin{equation}
R_C^{\mathrm{stab}} = \int_\Omega \tau_C \big( \mathbf{v} \cdot \nabla\delta C \big)\, r_C\, \mathrm{d}\Omega, \qquad
\tau_C = \frac{h}{2|\mathbf{v}|} \left( \coth \mathrm{Pe} - \frac{1}{\mathrm{Pe}} \right), \qquad
\mathrm{Pe} = \frac{|\mathbf{v}|\, h}{2\,\Phi_f (D + a_L |\bm{v}_s|)}
\label{eq:supg}
\end{equation}
where $h$ is the element size, $\mathbf{v} = \mathbf{w} + \Phi_f D \beta_H\, \nabla\sigma_H$ is the advective velocity of \eqref{eq:flux}, $\mathrm{Pe}$ the element P\'eclet number, and $r_C$ the residual of the strong form of \eqref{eq:transport}. The term is switched off for $\mathrm{Pe} \le 1$.

\subsection{Acceleration of the Staggered Passes}
\label{app:acceleration}
Let $\bm{x}_{(i-1)}$ denote the fields at the start of pass $i$ and $\tilde{\bm{x}}_{(i)}$ the fields obtained by one sweep through the groups, with the pass increment $\bm{f}_{(i)} = \tilde{\bm{x}}_{(i)} - \bm{x}_{(i-1)}$. Anderson acceleration of depth one~\cite{storvik2021accelerated} replaces the result of the sweep by the combination of the last two sweeps,
\begin{equation}
\bm{x}_{(i)} = a_{i-1}\, \tilde{\bm{x}}_{(i-1)} + a_i\, \tilde{\bm{x}}_{(i)}, \qquad
(a_{i-1}, a_i) = \arg\min_{a_{i-1} + a_i = 1} \big\| a_{i-1}\, \bm{f}_{(i-1)} + a_i\, \bm{f}_{(i)} \big\|
\label{eq:anderson}
\end{equation}
where the coefficients follow from the Gram matrix of the increments. Whenever the residual increases from one pass to the next, the scheme switches to successive over-relaxation~\cite{farrell2017linear},
\begin{equation}
\bm{x}_{(i)} = \bm{x}_{(i-1)} + \omega_{\mathrm{SOR}} \big( \tilde{\bm{x}}_{(i)} - \bm{x}_{(i-1)} \big), \qquad \omega_{\mathrm{SOR}} = 1.8
\label{eq:relaxation}
\end{equation}
which is applied field by field in the order of the sweep. Each field is therefore solved again with the relaxed values of the fields before it. While the residual decreases, the plain sweeps are accepted. After five consecutive decreases, the stored history is cleared and Anderson acceleration is resumed. The same procedure is applied to the passes of all iterated schemes (Cases~2--5), with each group of the sweep relaxed in turn.

\subsection{Line Search}
\label{app:line_search}
In Cases~4 and~7, the step length $\beta$ in \eqref{eq:line_search} is obtained by the bisection line search of Heinzmann et al.~\cite{heinzmann2026iterative}, as the root of the directional derivative
\begin{equation}
\mathcal{L}(\beta) = \bm{R}\big( \bm{x}^{(k)} + \beta\, \Delta\bm{x}^{(k)} \big) \cdot \Delta\bm{x}^{(k)}
\label{eq:ls_directional}
\end{equation}
The root is bracketed in $[0, 1]$ and located by bisection. The full step is accepted when $\mathcal{L}$ does not change sign in the bracket. Otherwise, the bisection is stopped once the directional derivative has decreased sufficiently,
\begin{equation}
|\mathcal{L}(\beta)| \le c_2\, |\mathcal{L}(0)|
\label{eq:ls_stop}
\end{equation}
% src: include/monolithic_system.h:2190-2297 (bisection); parameters.h:705-713 (LBFGS Bisection relative slope tolerance), c_2 = 0.9 in output/newton_bisection09_20261101 decks (04_up, 05_newton)
with $c_2 = 0.9$. This is the curvature condition of the strong Wolfe conditions, with the value commonly used for Newton and quasi-Newton methods~\cite{nocedal2006numerical}. It avoids resolving the root more accurately than the Newton iteration requires. 
\FloatBarrier

\bibliographystyle{elsarticle-num}
\bibliography{references}

\end{document}